\RequirePackage{fix-cm}
\documentclass[usenatbib]{mnras}
\usepackage[T1]{fontenc}
\DeclareRobustCommand{\VAN}[3]{#2}
\let\VANthebibliography\thebibliography
\def\thebibliography{\DeclareRobustCommand{\VAN}[3]{##3}\VANthebibliography}
\usepackage{graphicx}
\usepackage{newtxtext,newtxmath}
\usepackage{amsmath} 
\usepackage{caption}
\usepackage{hyperref}
\usepackage{threeparttable}
\usepackage{float}
\usepackage{placeins} 
\usepackage{titlesec}
\usepackage{layout}
\usepackage{multirow}
\usepackage{multicol}
\titleformat*{\subsubsection}{\bfseries}
\DeclareUnicodeCharacter{05BF}{\textsuperscript{}}
\usepackage{tabularx}
\newcommand{\Rvir}[1][]{R_{\mathrm{vir}#1}}
\newcommand{\Mvir}[1][]{M_{\mathrm{vir}#1}}
\newcommand{\mach}{\mathcal{M}}
\newcommand{\msun}{\,{\rm M}_\odot}

\newcommand{\zsun}{\,{\rm Z}_\odot}

\newcommand{\cm}{\,{\rm cm}}
\newcommand{\kpc}{\,{\rm kpc}}
\newcommand{\Tvir}{T_{\rm vir}}
\newcommand{\trident}{{\sc trident}}
\newcommand*{\ditto}{\texttt{"}}

\newcommand{\NHI}{N_{\rm HI}}
\newcommand{\NH}{N_{\rm H}}

\newcommand{\cloudy}{{\sc cloudy}}
\newcommand{\bt}{b_{\rm t}}

\newcommand{\TPIE}{T_{\rm PIE}}
\newcommand{\rhomean}{\langle\rho\rangle}
\newcommand{\vc}{v_{\rm c}}
\newcommand{\cspie}{c_{\rm s, PIE}}
\newcommand{\nH}{n_{\rm H}}
\newcommand{\sigmat}{\sigma_{\rm turb}}
\newcommand{\ur}{\bar{u}_r}
\renewcommand{\rhomean}{{\bar{\rho}}}
\newcommand{\nhmean}{\bar{n}_{\rm H}}
\newcommand{\kms}{\,{\rm km}\,{\rm s}^{-1}}
\newcommand{\fcgm}{f_{\rm CGM}}
\newcommand{\K}{\,{\rm K}}
\newcommand{\NHIatt}{\tilde{N}_{\rm HI}}
\title[Turbulence-dominated CGM]{The circumgalactic medium of $\sim L^\star$ galaxies at $z\approx1.5$ traced by DESI: evidence that the inner CGM has not yet become thermally supported}

\author[A. Kakoly et al.]{
Aharon Kakoly$^{1}$\thanks{E-mail: aharonkakoly@mail.tau.ac.il},
Jonathan Stern$^{1}$,
Ting-Wen Lan$^{2,3,4}$,
\newauthor
Claude-Andr\'e Faucher-Gigu\`ere$^{5}$,
Sean D. Johnson$^{6}$,
Nishant Mishra$^{6}$,
J. Xavier Prochaska$^{7,8,9,10}$
\\
$^{1}$School of Physics and Astronomy, Tel Aviv University, Tel Aviv 69978, Israel\\
$^{2}$Graduate Institute of Astrophysics, National Taiwan University, Taipei 10617, Taiwan\\
$^{3}$Department of Physics and Center for Theoretical Physics, National Taiwan University, Taipei 10617, Taiwan\\
$^{4}$Institute of Astronomy and Astrophysics, Academia Sinica, Taipei 10617, Taiwan\\
$^{5}$Department of Physics and Astronomy and Center for Interdisciplinary Exploration and Research in Astrophysics (CIERA),\\
\hspace*{0.3cm} Northwestern University, 1800 Sherman Avenue, Evanston, IL 60201, USA\\
$^{6}$Department of Astronomy, University of Michigan, Ann Arbor, MI 48109, USA\\
$^{7}$Department of Astronomy and Astrophysics, University of California, Santa Cruz, CA 95064, USA\\
$^{8}$University of California Observatories, Lick Observatory, Santa Cruz, CA 95064, USA\\
$^{9}$Kavli Institute for the Physics and Mathematics of the Universe, University of Tokyo, Kashiwa 277-8583, Japan\\
$^{10}$Division of Science, National Astronomical Observatory of Japan, Mitaka, Tokyo 181-8588, Japan
}

\pubyear{2026} 

\date{Accepted XXX. Received YYY; in original form ZZZ}
\begin{document}

\label{firstpage}
\pagerange{\pageref{firstpage}--\pageref{lastpage}}
\maketitle

\begin{abstract}
Rest-frame UV absorption spectra are a primary probe of the circumgalactic medium (CGM), and are often interpreted assuming that they trace discrete clumps embedded in a hot, non-UV absorbing medium. We develop an alternative physical model to interpret circumgalactic UV absorption, and compare it with FIRE simulations and DESI observations of $\lesssim10^{12}\msun$ halos at $z\approx1.5$. The model assumes that absorbers trace a volume-filling medium that is cool $(\gtrsim10^4\K)$ and highly turbulent ($\sigmat$ comparable to the halo virial velocity), with a broad lognormal density distribution at each radius and a mean density declining outwards, as expected when hot gas $(\sim10^6\K)$ cools rapidly. 
We demonstrate that the assumptions of the model apply in FIRE simulations at radii $\sim0.1-0.5\Rvir$, where $\Rvir$ is the halo virial radius. 
We further show that the model reproduces mean equivalent widths of rest-UV transitions observed with DESI (\ion{Mg}{i}, \ion{Mg}{ii}, \ion{Fe}{ii}, \ion{Al}{ii}, \ion{Al}{iii}, \ion{C}{iv}), assuming a CGM mass of $0.5\pm0.2$ times the halo baryon budget and a metallicity of \(Z(0.2R_{\rm vir})/{\rm Z}_\odot=0.5\pm0.2\). \ion{Al}{iii} transitions provide particularly useful constraints on the inferred parameters since they are less affected by saturation than transitions from more abundant elements.
The inferred inner CGM metallicity is consistent with the ISM metallicity in the central galaxy, while the inferred CGM mass is consistent with total CGM mass estimates based on the kinetic Sunyaev-Zeldovich effect around the same DESI emission line galaxies.
Our results thus suggest that the hot phase and thermal pressure support are subdominant in the inner CGM of $\sim L^\star$ galaxy halos at $z\approx1.5$.
\end{abstract}

\section{INTRODUCTION}
\label{s:introduction}

The structure and evolution of gaseous systems are fundamentally shaped by the forces that oppose gravity. Rotation supports galactic gas disks, thermal pressure supports the intracluster medium, turbulent motions provide substantial support in molecular clouds, and radiation pressure dominates in the most massive stars. \textit{What provides the dominant support against gravity in the circumgalactic medium (CGM)?} Extending from outside the galactic disk to the halo virial radius $R_{\rm vir}$, the CGM regulates the exchange of mass, metals, energy, and angular momentum between galaxies and their surroundings \citep{Tumlinson17, FaucherGiguere23}. Identifying its dominant form of support is therefore central to understanding how galaxies form and evolve. 

\begin{figure*}
  \centering
  \includegraphics[width=0.9\textwidth, height=\textheight, keepaspectratio]{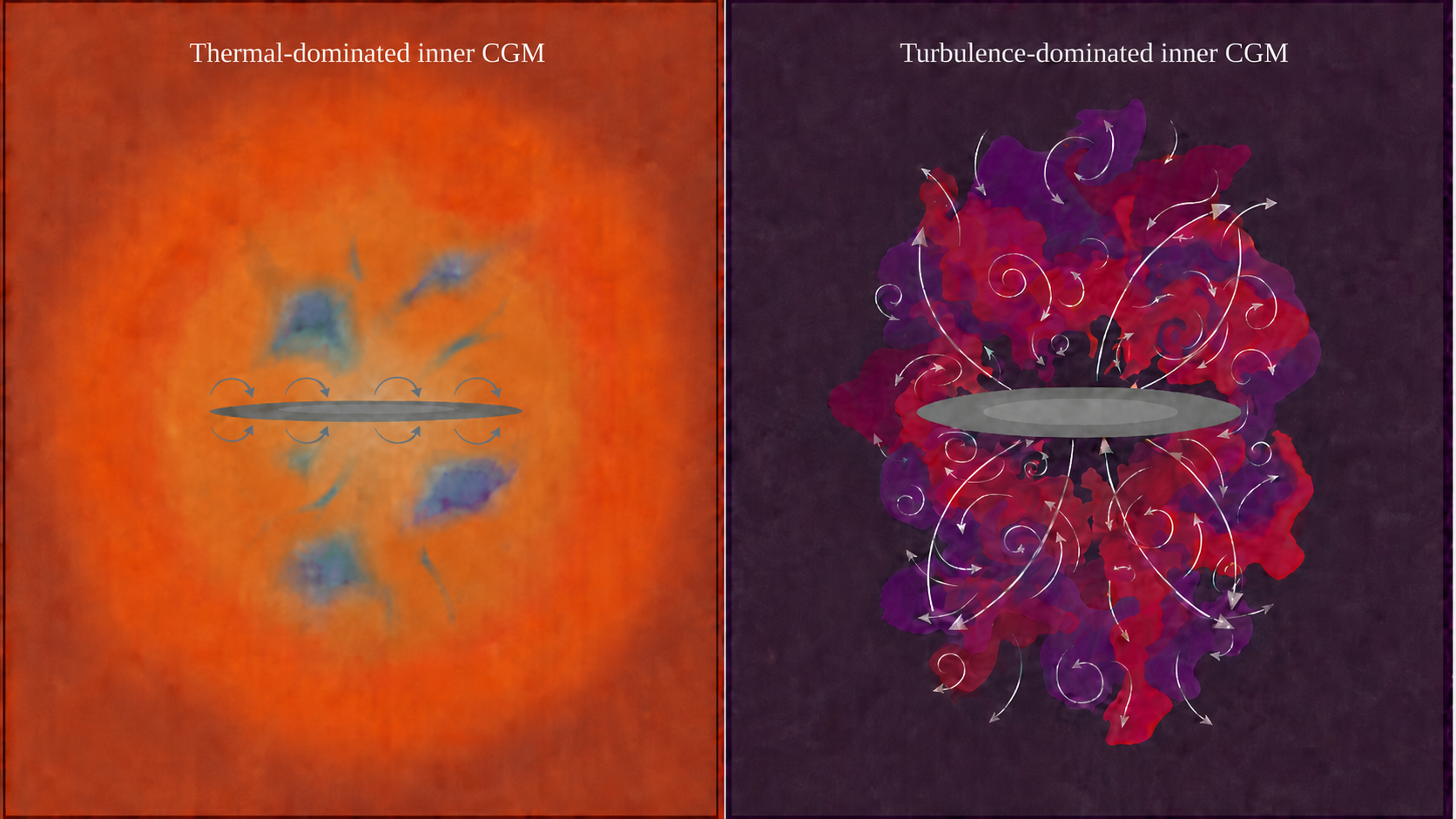}
  \caption{Schematic illustrations of the common `multi-phase' paradigm for the CGM (\textit{left}), and of an alternative turbulence-dominated picture predicted to be applicable to the CGM of blue $\lesssim L^\star$ galaxies (\textit{right}). In the common picture, most CGM energy is thermal, with a hot and quasi-static volume-filling phase and embedded cooler structures. In the turbulence-dominated regime, which is the focus of this work, most of the CGM is in turbulence and bulk flows powered by accretion and feedback. The galactic ISM disk is expected to be thinner in the thermal-dominated regime.} \label{fig:Plot_Number_1_Schematic_Comparison_Between_Two_Physical_Pictures_of_the_CGM}
\end{figure*}

A widely adopted picture is that the CGM is primarily thermal pressure supported. In this framework, most of the halo volume is filled with a hot, quasi-static atmosphere near the halo virial temperature ($T_{\rm vir}\sim10^6\,{\rm K}$ for $\sim L^\star$ galaxies), while cooler gas ($\sim10^4-10^5\K$) occupies embedded clouds and filaments (Figure~\ref{fig:Plot_Number_1_Schematic_Comparison_Between_Two_Physical_Pictures_of_the_CGM}, left). 
Rest-frame UV absorption, one of the main observational probes of the CGM, is commonly interpreted within this framework: low-ionization species are assumed to trace the cool, photoionized structures, while more highly ionized species arise in warmer gas at their interfaces with the hot medium \citep{Tumlinson17}.
This picture however presents two significant limitations. First, direct detections of hot atmospheres are limited to the Milky Way and nearby massive spirals \citep{Anderson16, Bregman18, Bregman22, Zhang24a, Zhang24b, Zhang25}, leaving their properties poorly constrained in many of the systems studied through UV absorption. The cooler CGM gas, though more readily detected, is difficult to model, in part because its evolution depends on the interaction with the hot phase where radiative cooling, turbulent mixing, and other transport processes act on scales that are often unresolved in halo simulations \citep{McCourt18, Gronke18, GronkeOh20, Schneider18, Fielding20, Tan23}. Consequently, interpreting observables within this framework requires assumptions about both a poorly observed ambient medium and the small-scale physics of its interaction with UV-absorbing structures.

An alternative model invokes cosmic ray pressure as the dominant source of support in the CGM \citep{Ji20, Ji21, Hopkins20_differentCRmodels, Hopkins21_CRtransport, RodriguezMontero24, Weber25}. 
Here we investigate a third possibility, where the CGM is predominantly cool and supported primarily by turbulent and kinetic pressure (Fig.~\ref{fig:Plot_Number_1_Schematic_Comparison_Between_Two_Physical_Pictures_of_the_CGM}, right). This regime is expected in low-mass halos ($\lesssim 10^{11}\msun$) and at inner radii of intermediate-mass halos ($\sim 10^{11}-10^{12}\msun$), where gas heated to $T_{\rm vir}$ cools faster than the halo dynamical time. In such rapidly cooling regions, much of the gas is near its photoionization equilibrium temperature of $\sim10^4\,{\rm K}$, most of the CGM energy is in turbulent and coherent gas motions, while thermal energy and hot gas are subdominant and limited to localized and transient radiative shocks \citep{Fielding17, Stern20, Stern21A, Stern21B, Lochhaas20, Gurvich23, Pandya23}. In this regime, turbulent velocities are comparable to the halo circular velocity, sustained by accretion \citep{Goldner2026} and by feedback, while the highly supersonic turbulence produces a broad distribution of densities at each radius \citep{Kakoly25, Sun26}.

Such a predominantly cool, turbulence-dominated CGM requires a different approach to interpreting circumgalactic UV absorption. In this framework the observed absorption traces the volume-filling CGM phase rather than localized clumps as in the standard picture, and the density statistics of supersonic turbulence are central to inferring CGM mass and metal content. The absorbers trace density fluctuations within the volume-filling medium, with low-ionization species arising preferentially in its denser regions and higher-ionization species sampling lower-density gas \citep{Kakoly25}. 

Large spectroscopic surveys are particularly well suited to testing the turbulent CGM picture, since averaging over many sightlines allows us to reduce variance associated with turbulence stochasticity while controlling for halo mass, redshift, and impact parameter. 
The Dark Energy Spectroscopic Instrument (DESI) provides thousands of foreground galaxy--background quasar pairs for measuring circumgalactic absorption at $z\simeq1.5$ \citep{Lan25}, building on earlier absorption studies based on SDSS \citep{Lan14, Lan20, Anand21}.
The trade-offs are that DESI spectra have coarser spectral resolution of $\approx100\kms$ relative to the $\approx20\kms$ resolution of HST-COS often used in smaller samples \citep[e.g.][]{Bordoloi11, Werk13, Johnson17, Prochaska17, Chen20, Wilde20}, and that DESI spectra are limited to observed optical wavelengths. DESI therefore offers strong constraints on ensemble-averaged absorption at redshifts of $z\gtrsim1$ while retaining less information about the internal structure of individual absorbers. 

In this paper, we develop an idealized model for UV absorption from a turbulence-dominated inner CGM, combining a statistical description of the gas density and velocity distributions with photoionization calculations. Using an idealized model complements making predictions based on cosmological simulations as done in \cite{Kakoly25}, since we can vary model parameters and assumptions independently, thus clarifying how each of them shapes absorption observables. 
Our approach also complements traditional 1D photoionization models, which constrain individual absorbing components without specifying how they relate to the global CGM structure. Our model, in contrast, connects multiple ions to different density intervals within a single halo-filling medium.
We compare the predictions of the idealized model both with FIRE-2 cosmological zoom simulations \citep{Hopkins18}, and with DESI measurements of Mg\,\textsc{i}, Mg\,\textsc{ii}, Fe\,\textsc{ii}, Al\,\textsc{ii}, Al\,\textsc{iii}, and C\,\textsc{iv} absorption around $\sim L^\star$ star-forming galaxies at $z\simeq1.5$ \citep{Lan25}. This comparison both tests whether a cool, volume-filling turbulent medium can account for the absorption observed by DESI, and constrains the CGM mass and metallicity in these halos. Comparison of the model with high-resolution HST-COS measurements is left for future work. 

This paper is organized as follows. In Section~\ref{s:model_structure} we present the turbulence-dominated CGM model and derive its predicted ion column-density profiles. Section~\ref{s:fire_parameter_estimates} compares the model assumptions with FIRE cosmological simulations, while Section~\ref{s:comparison_observations} describes the equivalent-width calculation and compares the predictions with DESI measurements. In Section~\ref{s:discussion}, we discuss the physical implications of our results and differences between model predictions and predictions based on mock absorption spectra through FIRE. We summarize in Section~\ref{s:summary}.
\section{A MODEL FOR TURBULENCE-DOMINATED CGM}
\label{s:model_structure}

In this section, we outline the thermodynamic structure of our turbulence-dominated CGM model, specifying the turbulent velocity, density profile, temperature, and metallicity. We then compute the resulting ionic column-density profiles.

\subsection{Turbulent velocity}
\label{s:v}
Under quasi-steady and quasi-spherical conditions, momentum conservation implies (see, e.g., \citealt{Lau13, Hennebelle21, Sultan24})
\begin{equation}
     \ur \frac{\partial \ur}{\partial r} + \frac{1}{\rhomean} \frac{\partial}{\partial r} \left( \frac{1}{3}\rhomean \sigmat^2 +\bar P_{\rm th}\right) + \frac{\vc^2}{r} = 0~,
\label{eq:momentum_eq turb}
\end{equation}
where $\rhomean$ is the mean gas density, $\ur$ is the mean radial velocity, $\sigmat$ is the 3D turbulent velocity dispersion (assumed isotropic), and $P_{\rm th}$ is the mean thermal pressure. The halo circular velocity is
\begin{equation}
\vc\equiv\sqrt{\frac{GM(<r)}{r}}\approx v_{\rm vir}~,
\label{eq:vc}
\end{equation}
where $v_{\rm vir}$ is the virial velocity, and the approximation holds since halo potentials are close to isothermal. 

In the rapid-cooling regime, any thermal energy produced in virial or turbulent shocks is radiated away on a timescale shorter than the dynamical time (e.g.~\citealt{Fielding17}), so we can neglect the thermal pressure term in eqn.~(\ref{eq:momentum_eq turb}). 
\citet{Goldner2026} recently showed that the inertial term can also be neglected in this regime, especially in the inner CGM. This follows because compression transfers energy from the mean flow to turbulence until the inflow becomes limited by turbulent dissipation, a process known as `adiabatic heating' of turbulence \citep{Robertson12, Murray15}. Although \citeauthor{Goldner2026} reached this conclusion for pure accretion flows, we expect it to hold also when feedback provides additional turbulent stirring. Thus, eqn.~(\ref{eq:momentum_eq turb}) implies that turbulent pressure balances gravity when the inertial and thermal terms can be neglected, and we get
\begin{equation}
 \sigmat \approx \vc \approx v_{\rm vir} ~.
 \label{eq:sigmat expectation}
\end{equation}
This relation is supported by analyses of rapidly cooling CGM in the FIRE simulations \citep{Kakoly25, Sun26}, and we demonstrate this agreement further below. 

To estimate $v_{\rm vir}$ we assume a halo overdensity as in \cite{Bryan98}, which gives
\begin{eqnarray}
    v_{\rm vir} \approx 180
    \left(\frac{M_{\rm halo}}{10^{12}\msun}\right)^{1/3}
    \left(\frac{1+z}{2.5}\right)^{1/2}\kms ~.
\end{eqnarray}
where the adopted exponents are accurate for a flat Universe when dark energy is neglected.

\subsection{Gas temperature and Mach number}\label{s:T}

In the rapidly cooling regime, we expect most of the CGM mass to lie near the photoionization-equilibrium (PIE) temperature $\TPIE$, approximately equal to $10^4\K$ under optically thin conditions.
This relatively low temperature is a result of turbulent shocks being highly radiative, so post-shock gas cools rapidly back to $\TPIE$. Quantitatively, only a small fraction of the gas, of order the ratio of the post-shock cooling time to the turnover time, is expected to be at $T\sim\Tvir$ at any given time, and even this may be an overestimate if turbulent mixing with cooler gas accelerates the cooling of post-shock gas \citep{Metzger25}.
We thus neglect this subdominant hot component in our model and approximate the gas temperature as
\begin{equation}
    T = \TPIE(\nH,\NHIatt) ~,
\label{eq:T rapid cooling}
\end{equation}
where $\TPIE$ is computed with \cloudy\ as a function of the hydrogen number density $\nH$ and the neutral hydrogen shielding column $\NHIatt$, as described below.

Equations~(\ref{eq:sigmat expectation}) and (\ref{eq:T rapid cooling}) imply a turbulent Mach number of
\begin{equation}
    \mathcal{M}\equiv\frac{\sigmat}{\cspie} \approx10\frac{v_{\rm vir}}{150\kms}\left(\frac{\TPIE}{10^4\K}\right)^{-0.5} ~.
    \label{eq:mach}
 \end{equation}
 where $\cspie\approx15\kms$ is the adiabatic sound speed of gas with $T=\TPIE$. Rapidly cooling CGM are thus expected to be highly supersonic. 

\subsection{CGM density distribution}
\label{s:density_model}

\begin{figure*}
  \centering
  \includegraphics[width=\textwidth, height=\textheight, keepaspectratio]{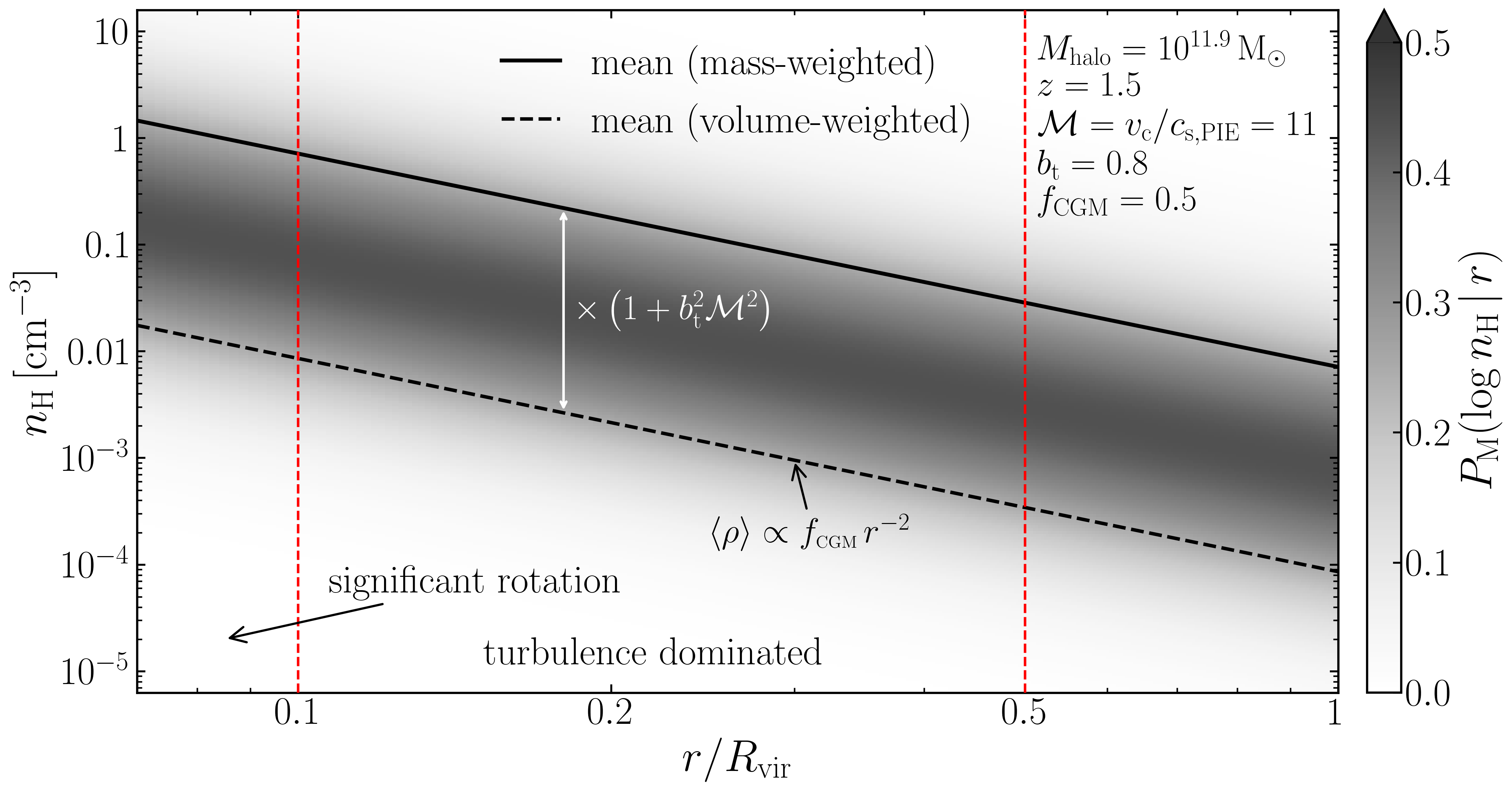}
  \caption{Assumed gas density distribution in the turbulence-dominated CGM model. The mean density profile (black lines) scales as $r^{-2}$ with a normalization set by $f_{\rm CGM}$, the CGM mass relative to the halo baryon budget. At every radius the density has a lognormal distribution with width set by the turbulent Mach number $\mathcal{M}$ (grayscale shows mass-weighted distribution), where $\mathcal{M}$ is set to equal the virial velocity divided by the sound speed of $T=10^4\K$ gas. The shown distribution is for a $10^{11.9}\msun$ halo at $z=1.5$, and assumes \(f_{\rm CGM}=0.5\) and \(b_{\rm t}=0.8\). Vertical red lines mark the radial interval over which the turbulence-dominated model is likely applicable: at \(r\lesssim0.1R_{\rm vir}\) rotation is likely dynamically important, while at \(r\gtrsim0.5R_{\rm vir}\) thermal energy likely dominates.}
  \label{fig:Plot_Number_2_Analytic_Model_nH_vs_r_Profile} 
\end{figure*}
We assume that the mean CGM density scales with radius as in an isothermal sphere ($\rhomean\propto r^{-2}$), as expected for a turbulence-dominated CGM where $\sigmat$ is approximately constant throughout the halo \citep{Goldner2026}. This scaling is also consistent with rapidly cooling CGM in FIRE simulations, as shown in \cite{Stern21B} and below.
The normalization of the mean density profile is parameterized using $\fcgm$, the CGM mass relative to the halo baryon budget:
\begin{equation}
\fcgm\equiv \frac{\int_0^{\Rvir} 4\pi r^2\rhomean dr}{
\,\frac{\Omega_{\rm b}}{\Omega_{\rm m}}\,M_{\rm vir}}~.
\label{eq:Mgas_def}
\end{equation}
Defining also the mean hydrogen number density as $\nhmean=(0.7/m_{\rm p})\rhomean$ where \(m_{\rm p}\) is the proton mass and $0.7$ is the hydrogen mass fraction, and using the \cite{Bryan98} formula for the halo overdensity, we obtain that 
\begin{equation}
\nhmean=
2.3\times10^{-3}\,
\left(\frac{r}{0.2\Rvir}\right)^{-2}
\left(\frac{\fcgm}{0.5}\right)
\left(\frac{1+z}{2.5}\right)^3\cm^{-3}~,
\label{eq:nH_Rvir_scaled}
\end{equation}
where $\Rvir$ is the halo virial radius. The total hydrogen column at impact parameter $R_\perp$ is therefore
\begin{equation}
\NH= 5.2\cdot10^{20}\,
\left(\frac{R_\perp}{0.2\Rvir}\right)^{-1}
\left(\frac{\fcgm}{0.5}\right)
\left(\frac{1+z}{2.5}\right)^3
\left(\frac{\Rvir}{120\kpc}\right)\cm^{-2}
\label{eq:NH}
\end{equation}

At each radius, the gas density distribution is assumed to be lognormal, as seen in turbulent box simulations of supersonic isothermal turbulence \citep[e.g.,][]{Federrath08} and in FIRE and idealized CGM simulations when turbulence dominates \citep[and see below]{Kakoly25, Sun26, Goldner2026}. We use the standard definition of the logarithmic density contrast
\begin{equation}
s
\equiv
\ln\!\left[
\frac{n_{\rm H}}
{\nhmean(r)}
\right],
\label{eq:s_definition}
\end{equation}
and thus the volume-weighted density PDF is
\begin{equation}
P_V(s)
=
\frac{1}{\sqrt{2\pi}\,\sigma_s}
\exp\!\left[
-\frac{\left(s+\sigma_s^2/2\right)^2}
{2\sigma_s^2}
\right].
\label{eq:P_s_new}
\end{equation}
with a variance $\sigma_s^2$ of
\begin{equation}
\sigma_s^2=\ln\!\left(1+b_{\rm t}^2\mathcal{M}^2\right)~.
\label{eq:sigma_s_new}
\end{equation}
In this equation $\bt$ is a parameter in the range $0.3-1$ which depends on the turbulence driving mechanism \citep{Federrath08}\footnote{We use $\bt$ rather than the standard $b$ notation, to differentiate from the absorption line width $b$ used below.}, and $\mach$ is given by eqn.~(\ref{eq:mach}). 
Analyses of turbulence-dominated CGM in FIRE suggest \(b_{\rm t}\approx0.8\) \citep{Kakoly25,Sun26}. The corresponding mass-weighted distribution is 
\begin{equation}
 P_M=e^sP_V ~.
 \label{eq:P_M}
\end{equation}

Figure~\ref{fig:Plot_Number_2_Analytic_Model_nH_vs_r_Profile} plots the assumed density structure in the turbulence-dominated CGM model, for a \(10^{11.9}\msun\) halo at \(z=1.5\), implying \(\sigmat=v_{\rm c}=170\kms\), and assuming \(f_{\rm CGM}=0.5\), \(b_{\rm t}=0.8\), and \(\cspie=15\kms\), which imply \(\mathcal{M}=11.3\) and \(\sigma_s\simeq2.1\). The figure highlights the characteristic decrease of density outwards and the broad range of densities at any given radius. The grayscale shows the mass-weighted density distribution. 
 
Fig.~\ref{fig:Plot_Number_2_Analytic_Model_nH_vs_r_Profile} also marks the radial interval over which the turbulence-dominated model is assumed to apply. The inner boundary is set by the circularization radius, which we take to be \(r_{\rm circ}\approx0.1\Rvir\) following \cite{Stern21A}. At smaller radii, angular-momentum support and the disk--halo interface become important, so the assumption of a quasi-spherical turbulent CGM in eqn.~(\ref{eq:momentum_eq turb}) is no longer appropriate. The rough outer boundary of $\approx0.5\Rvir$ is set by the radius where the cooling time equals the free-fall time (the sonic radius, see \citealt{Stern20} and \citealt{Goldner2026}). Beyond this radius, the CGM is dominated by the hot phase and supported by thermal pressure, as shown below using the FIRE simulations. We emphasize that both these boundaries are approximate and halo-dependent, rather than sharp transitions.

\subsection{Radial metallicity profile}

We assume that the metallicity varies with radius as a power law
\begin{equation}
Z(r)
=
Z(0.2R_{\rm vir})
\left(
\frac{r}{0.2R_{\rm vir}}
\right)^{\alpha_Z},
\label{eq:Z_profile_new}
\end{equation}
where we parameterize the profile by its metallicity at the reference radius $0.2R_{\rm vir}$ and its logarithmic slope $\alpha_Z$. At each radius, we assume a uniform metallicity across the density distribution.
Relative abundance ratios are assumed to be solar \citep{Asplund2021}, and depletion of metals onto dust grains is neglected (see discussion below). 

The model therefore has four free parameters at fixed halo mass and redshift: the CGM mass fraction $\fcgm$, the turbulent driving parameter $\bt$, the metallicity normalization $Z(0.2\Rvir)$, and the metallicity slope $\alpha_Z$.

\subsection{Ion column densities}
\label{s:ion_fractions}

\begin{figure}
  \centering
  \includegraphics[width=\columnwidth, height=\textheight, keepaspectratio]{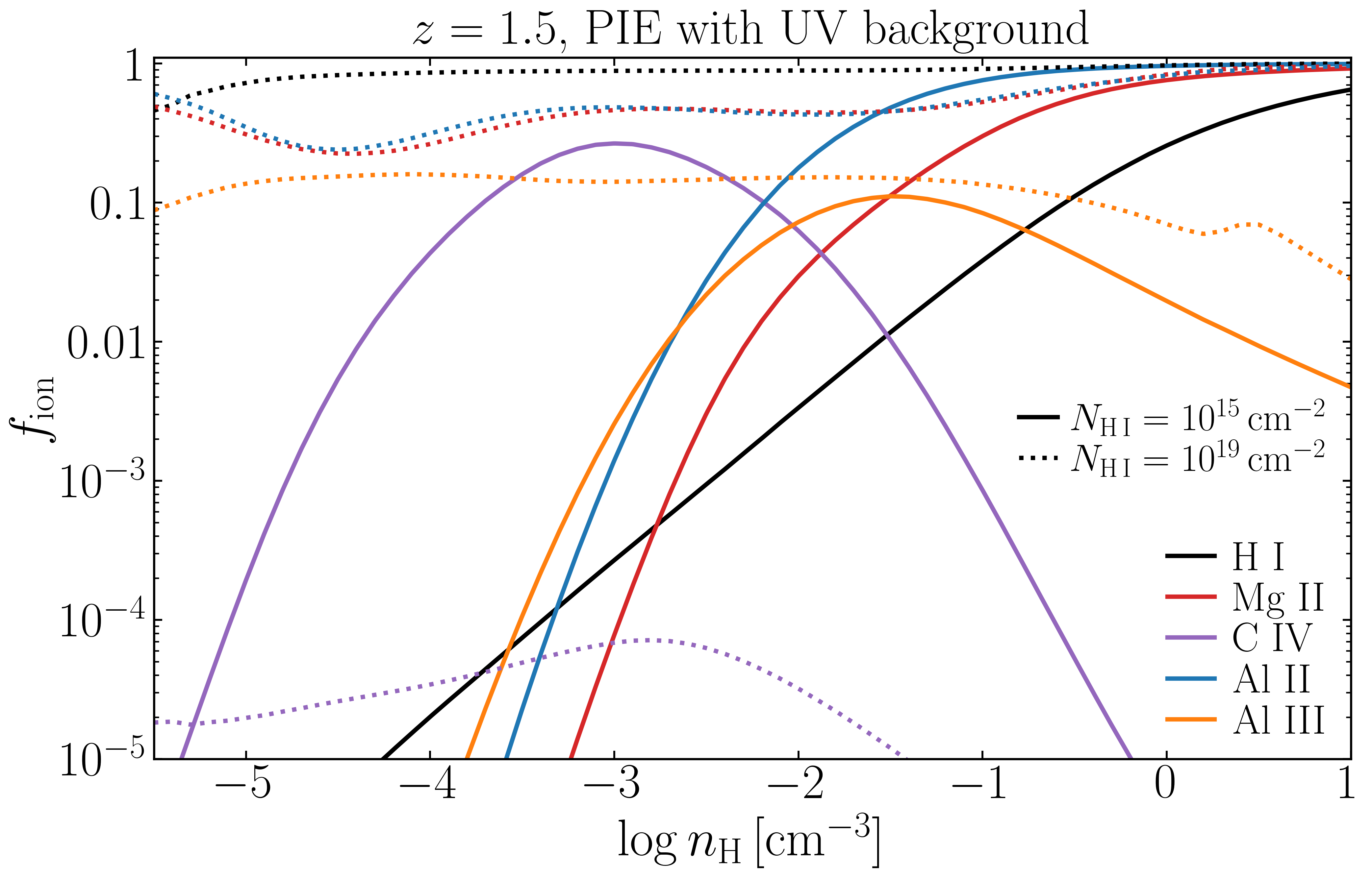}
  \caption{Ionization fractions versus gas density in the model, calculated with \cloudy\ assuming photoionization equilibrium (PIE) with the UV background. Different colors show different ions, with solid lines for \(N_{\ion{H}{i}}=10^{15}\cm^{-2}\) (negligible shielding) and dotted lines for \(N_{\ion{H}{i}}=10^{19}\,{\rm cm^{-2}}\) (significant shielding). Low ionization species have large ion fractions at high densities or at large shielding columns, whereas \ion{C}{iv} is favored at lower densities in non-shielded gas.}
  \label{fig:Plot_Number_3_Analytic_Model_f_ion_vs_nH} 
\end{figure}

\begin{figure}
  \centering
  \includegraphics[width=\columnwidth, height=\textheight, keepaspectratio]{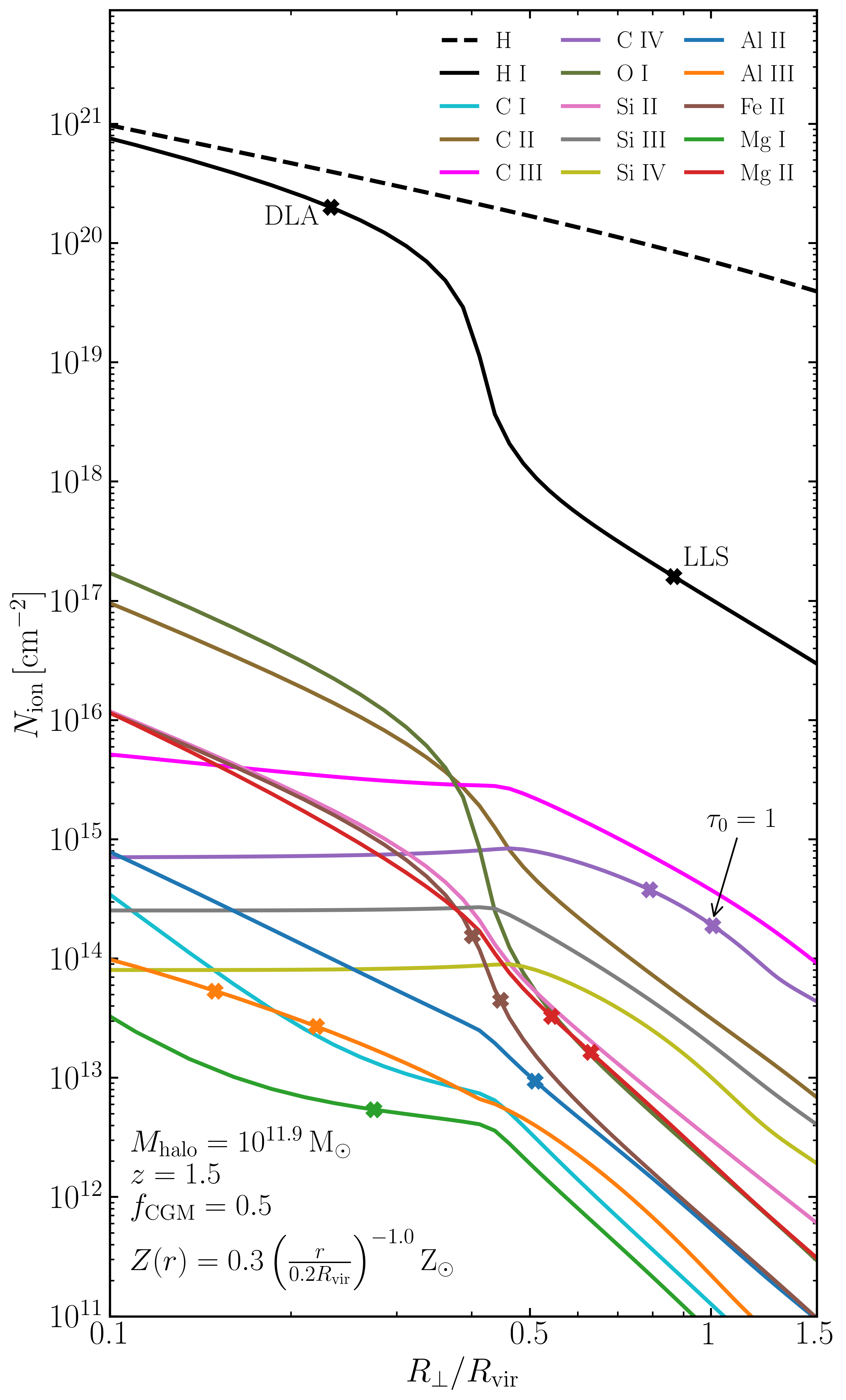}
  \caption{Mean ion column density profiles in the turbulence-dominated CGM model, for a $10^{11.9}\msun$ halo at $z=1.5$. Assumed model parameters are noted. Colored crosses mark columns where the UV transitions listed in Table~\ref{table:transitions} reach unit optical depth at line center, for our estimate of line width $b$ (Section~\ref{s:W}). 
  The two black crosses on the \ion{H}{i} curve mark the column-density thresholds for Lyman-limit systems and damped Ly$\alpha$ absorbers. Note that the \ion{Al}{iii}\ lines remain unsaturated down to small impact parameters and are therefore particularly sensitive to the total metal column.} \label{fig:Plot_Number_4_Analytic_Model_N_ion_vs_R_perp_Plus_CLOUDY} 
\end{figure}

To test the turbulence-dominated CGM model against UV absorption data, we need to derive the columns of different ions as a function of impact parameter \(R_\perp\). To this end
we define \(l\) as a coordinate along a line of sight, where \(l=0\) at the point of closest approach to the halo center. The three-dimensional radius $r$ at each line-of-sight position is therefore
\begin{equation}
r(l)
=
\sqrt{R_\perp^2+l^2}~,
\label{eq:r_l_geometry}
\end{equation}
and the total ion column density is calculated via
\begin{equation}
N_{\rm ion}(R_\perp)
=
2\int_{0}^{l_{\rm max}}
\left\langle
n_{\rm ion}
\right\rangle_s
\,{\rm d}l ,
\label{eq:N_ion}
\end{equation} 
where $l_{\rm max}=2\Rvir$ and $\left\langle
n_{\rm ion}
\right\rangle_s$ is the ion number density averaged over the lognormal distribution from eqn.~(\ref{eq:P_M}):
\begin{equation}
\left\langle n_{\rm ion}\right\rangle_s
=
\bar{n}_X
\int_{-\infty}^{\infty}
f_{\rm ion}(\nhmean e^s,\NHIatt)P_M\!\left(s\right)
\,{\rm d}s .
\label{eq:mean_nion}
\end{equation}
Here, $\bar{n}_{\rm X}$ is the mean number density of element ${\rm X}$, equal for metals to $({\rm X}/{\rm H})_\odot(Z/\zsun)\nhmean$, and $f_{\rm ion}$ is the fraction of element ${\rm X}$ in the relevant ionization state. 
The value of $f_{\rm ion}$ depends on both the hydrogen number density $\nH=\nhmean e^s$ and on the shielding column $\NHIatt$ calculated via
\begin{equation}
\NHIatt
=
\int_l^{l_{\rm max}}
\langle n_{\rm HI}\rangle_s\,{\rm d}l'.
\label{eq:NH_fid_l}
\end{equation}
We use the `$\sim$' superscript to differentiate between $\NHIatt$ defined here and the total \ion{H}{i}\ column along the sightline $\NHI$ defined in eqn.~(\ref{eq:N_ion}). 
Note that all terms in eqn.~(\ref{eq:mean_nion}) depend on $r$, which is evaluated for the appropriate $l$ using eqn.~(\ref{eq:r_l_geometry}). Equations~(\ref{eq:mean_nion}) and (\ref{eq:NH_fid_l}) are evaluated self-consistently by integrating inward from $l_{\rm max}$. At each position, the current $\NHIatt$ is used to evaluate the ion fractions over the density distribution, and the resulting \ion{H}{i} density is used to update $\NHIatt$ for the next position. The integral in eqn.~(\ref{eq:mean_nion}) is evaluated numerically over a finite interval spanning $\pm 8\sigma_s$ about the mean value $s=-\sigma_s^2/2$. 

\begin{figure*}
  \centering
  \includegraphics[width=\textwidth, height=\textheight, keepaspectratio]{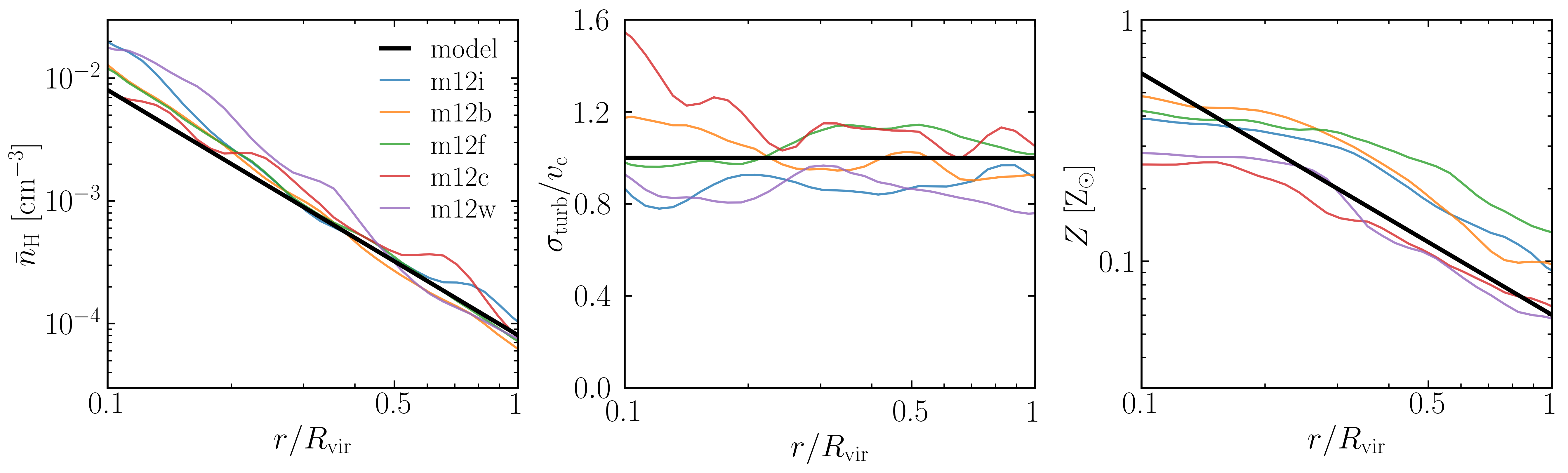}
   \caption{Properties of the turbulence-dominated CGM model for a $10^{11.9}\msun$ halo at $z=1.5$ (thick black lines), versus five FIRE zoom simulations (thin colored lines). Model parameters are $f_{\rm CGM}=0.5,\ Z(0.2\Rvir)=0.3\zsun,\ \alpha_Z=-1$.
   \textit{Left}: Volume-weighted mean density profiles. 
   \textit{Middle:} Ratio of turbulent velocity to circular velocity, assumed unity in the model.
   \textit{Right}: Gas metallicity profiles, assumed uniform at each radius in the model and mass-weighted in FIRE.} \label{fig:Plot_Number_5_FIRE_5Sims_Parameters_Variations_vs_Radius} 
\end{figure*}

To derive $f_{\rm ion}$ we use a series of \cloudy\ models (\citealt{Chatzikos23}, version 23.01) that span $10^{-7}<\nH<10^3\cm^{-3}$ with $\Delta\log\nH=0.1$. For each $\nH$ we calculate a 1D \cloudy\ model (a `slab') with a constant hydrogen number density $\nH$, a metallicity $0.3\zsun$, and a stop condition when the neutral hydrogen column of the slab reaches $10^{23}\cm^{-2}$. We assume the $z=1.5$ metagalactic UV background from \cite{Khaire2019} is incident on the illuminated surface of the slab. \cloudy\ divides the slab into thin `zones', and for each zone solves the ionization and thermal equilibrium equations while accounting for self-shielding against the incident radiation. Using this solution we calculate the ion fractions and photoionization equilibrium temperature as a function of \ion{H}{i}\ column between the illuminated surface and the zone. This results in tables $f_{\rm ion}(\nH,\NHIatt)$ used in eqn.~(\ref{eq:mean_nion}) and $\TPIE(\nH,\NHIatt)$ used in eqn.~(\ref{eq:T rapid cooling}). Note that our self-shielding estimate, which is based on a 1D geometry and the neutral \ion{H}{i} column, is a rough approximation. The limitations of this self-shielding approximation are discussed further in Section~\ref{s:thermo_structure}.

Figure~\ref{fig:Plot_Number_3_Analytic_Model_f_ion_vs_nH} plots several ionization fractions calculated with \cloudy, as a function of gas density for two fixed neutral hydrogen columns, \(\NHIatt=10^{15}\) and \(10^{19}\,{\rm cm^{-2}}\). As expected, low-ionization species have large ion fractions at relatively high \(n_{\rm H}\) and/or larger shielding columns, whereas \ion{C}{iv} is favored at lower densities and is suppressed in shielded gas.
Combining Figs.~\ref{fig:Plot_Number_2_Analytic_Model_nH_vs_r_Profile} and \ref{fig:Plot_Number_3_Analytic_Model_f_ion_vs_nH} indicates that low ions such as \ion{Mg}{ii} and \ion{Al}{ii} arise from gas near or above the mean density at \(r\sim0.1R_{\rm vir}\), while they arise from the overdense tail at larger radii. For example, at \(r=0.2R_{\rm vir}\) the densities of \(n_{\rm H}\sim0.01\) -- \(1\,{\rm cm^{-3}}\) traced by the low ions correspond to overdensities of \(n_{\rm H}/\bar n_{\rm H}\sim4\) -- \(400\), increasing to overdensities of \(\sim30\) -- \(3000\) at \(r=0.5R_{\rm vir}\). In contrast, \ion{C}{iv}, which arises in gas with \(n_{\rm H}\sim10^{-3}\)--\(10^{-2}\,{\rm cm^{-3}}\), traces gas closer to the local mean density over \(r\sim0.2\) -- \(0.5R_{\rm vir}\).

Figure~\ref{fig:Plot_Number_4_Analytic_Model_N_ion_vs_R_perp_Plus_CLOUDY} shows the predicted ion column density profiles as functions of impact parameter in the turbulence-dominated model, for a metallicity profile
\(Z(r)=0.3\,{\rm Z}_\odot\,(r/0.2R_{\rm vir})^{-1}\). Columns of low-ionization species such as \ion{Mg}{i}, \ion{Mg}{ii}, \ion{Al}{ii}, and \ion{Fe}{ii} continue to increase at small \(R_\perp\) due to the high mean density and large shielding columns at small radii. Higher-ionization species such as \ion{C}{iv} and \ion{Si}{iv} have flat columns at small $R_\perp$ since they are produced mainly at larger radii where densities and shielding columns are lower. Note that all predicted ion column densities increase inward down to $R_\perp=0.5\Rvir$. This suggests that the predictions at $R_\perp<0.5\Rvir$ are not strongly sensitive to conditions at $r>0.5\Rvir$ where model assumptions are less accurate.

\subsection{Characteristic extent of Lyman-limit absorption}

The black solid curve in Fig.~\ref{fig:Plot_Number_4_Analytic_Model_N_ion_vs_R_perp_Plus_CLOUDY} provides the predicted $\NHI$ in our model, which assumes photoionization equilibrium conditions. This curve can also be predicted analytically in the optically thin regime ($\NHIatt\lesssim10^{17.2}\cm^{-2}$), which makes the dependence on model parameters more apparent. In the optically thin limit, the neutral fraction scales linearly with density as seen in Fig.~\ref{fig:Plot_Number_3_Analytic_Model_f_ion_vs_nH}, so the mean neutral hydrogen density depends on $\langle n_{\rm H}^2\rangle$. Turbulent density fluctuations therefore enhance the neutral column by a factor $e^{\sigma_s^2}=1+b_t^2\mathcal M^2\approx b_t^2\mathcal M^2$ relative to gas at the mean density. 
Using eqns.~(\ref{eq:N_ion})--(\ref{eq:mean_nion}) we thus get
\begin{eqnarray}
    N_{\rm HI,\,opt.\,thin} &=& \iint \nhmean f_{\rm HI} P_M(s)dsdl = \int e^{\sigma_s^2}\nhmean f_{\rm HI}(\nhmean,0)dl\nonumber\\&\approx&0.8\cdot10^{17}\,\Gamma_{-12}^{-1}\cm^{-2}\times\nonumber\\ & & \left(\frac{\fcgm b_t\mach}{4}\right)^2\left(\frac{R_\perp}{\Rvir}\right)^{-3}
\left(\frac{1+z}{2.5}\right)^6\left(\frac{\Rvir}{120\kpc}\right) ~,\nonumber\\
\label{eq:NHI thin}
\end{eqnarray}
where $f_{\rm HI}(\nhmean,0)$ refers to the \ion{H}{i} fraction at mean density in the optically thin (non-shielded) limit, equal to $0.26\,\Gamma_{-12}^{-1}(\nhmean/\cm^{-3})$ where $\Gamma_{-12}$ is the \ion{H}{i}\ ionization rate in units of $10^{-12}\,{\rm s}^{-1}$. In the second equality we used eqn.~(\ref{eq:nH_Rvir_scaled}) for $\nhmean$. Eqn.~(\ref{eq:NHI thin}) accurately reproduces the \cloudy-based calculation shown in Fig.~\ref{fig:Plot_Number_4_Analytic_Model_N_ion_vs_R_perp_Plus_CLOUDY}, down to $R_\perp=0.5\Rvir$ where $\NHI\sim10^{18}\cm^{-2}$ and the optically thin limit breaks down.

Setting the predicted mean neutral hydrogen column in eqn.~(\ref{eq:NHI thin}) equal to the LLS threshold of $\NHI=10^{17.2}\cm^{-2}$ gives
\begin{equation}
    \frac{R_\perp(LLS)}{\Rvir} \approx 0.8\left(\frac{\fcgm b_t\mach}{4}\right)^{2/3}
\left(\frac{1+z}{2.5}\right)^2\left(\frac{\Rvir}{120\kpc}\right)^{1/3}\Gamma_{-12}^{-1/3}~.
\label{eq:RLLS}
\end{equation}
Note that the halo mass enters this relation through $\mach\propto \vc \propto M_{\rm h}^{1/3}$ and $\Rvir\propto M_{\rm h}^{1/3}$, so the direct dependence on halo mass is weak, namely $R_\perp(LLS)/\Rvir\propto M_{\rm h}^{1/3}$. The relatively large characteristic radius in eqn.~(\ref{eq:RLLS}) suggests that at $z>1$, we expect LLS to be common at all impact parameters $\lesssim 0.5\Rvir$ where the turbulence-dominated regime holds.

\section{COMPARISON WITH FIRE ZOOM SIMULATIONS}

\begin{figure*}
  \centering
  \includegraphics[width=\textwidth, height=\textheight, keepaspectratio]{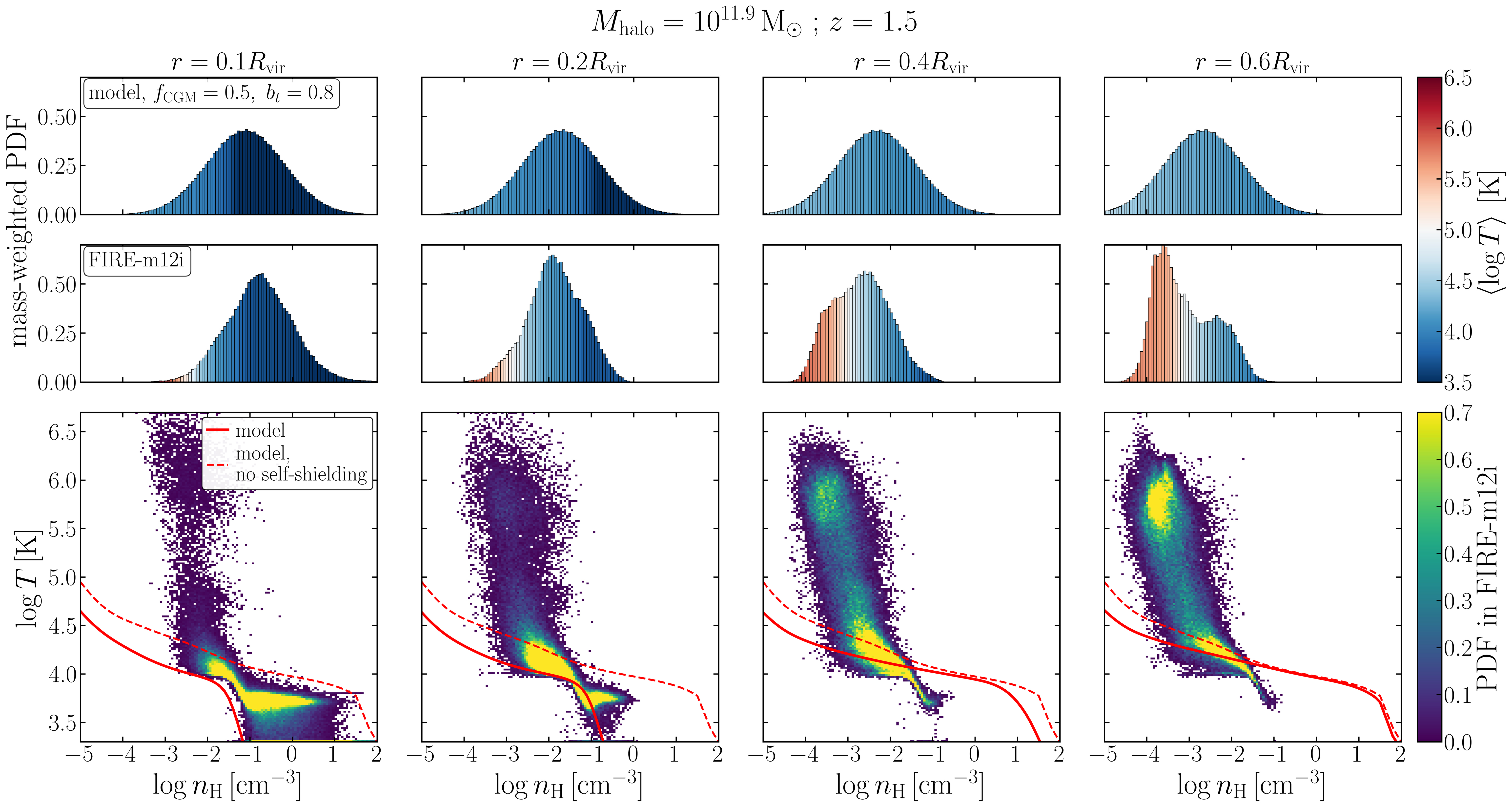}
  \caption{Density-temperature distribution in the turbulence-dominated model versus the FIRE-m12i simulation. \emph{Top two rows:} density distributions at four different radii, with color indicating average $\log T$ at each density. The top row shows the model, while the second row shows the $z=1.5$ snapshot of FIRE-m12i. \emph{Bottom row:} phase diagram in the FIRE snapshot (2D histogram) and the temperature-density relation of the model (solid red line). Gas temperature in the model is set by PIE with the UV background, while the dashed red curve plots the temperature when neglecting self-shielding. Note that at radii $0.1-0.4\Rvir$ (three left columns) the CGM in FIRE has a broad lognormal density distribution and is predominantly cool, consistent with model assumptions.} \label{fig:Plot_Number_6_Analytic_Model_vs_FIRE_m12i_Mass_Weighted_PDFs_nH_vs_T_Plus_CLOUDY}
\end{figure*}
\label{s:fire_parameter_estimates}
\label{sec:radial_structure_fire_parameters}
\label{s:thermo_structure}

In this section, we compare the assumptions of the model described above to FIRE-2 cosmological zoom-in simulations of five Milky Way-mass halos: m12i \citep{Wetzel16}, m12b \citep{GarrisonKimmel19}, m12f \citep{GarrisonKimmel17}, m12c \citep{GarrisonKimmel19}, and m12w \citep{Samuel20}. These simulations are part of the Feedback In Realistic Environments project\footnote{FIRE project website: \url{http://fire.northwestern.edu}.} (FIRE; \citealt{Hopkins14,Hopkins18,Hopkins23}) and are run with the \textsc{GIZMO} code \citep{hopkins15} in its meshless finite-mass mode. The FIRE-2 physics model includes radiative cooling and heating, star formation in dense self-gravitating gas, and explicit stellar feedback from radiation, stellar winds, and supernovae. Metal enrichment and sub-grid diffusion of metals and thermal energy are also included \citep{Hopkins17, Escala18}. A local approximation is used for estimating self-shielding \citep[see][]{Hopkins18}, and illumination is by the UVB from \cite{FaucherGiguere09} with contribution from local sources. The simulations considered here do not include feedback from active galactic nuclei.
All five runs have baryonic mass resolution \(m_{\rm b}=7100\,{\rm M_\odot}\). For each snapshot, the virial mass \(M_{\rm vir}\) and virial radius \(R_{\rm vir}\) of the central halo are identified with the Amiga Halo Finder (AHF; \citealt{Knollmann2009}), adopting the spherical-overdensity definition of \citet{Bryan98}. At $z=1.5$ we find $\Mvir$ in the range $10^{11.6}-10^{11.8}\msun$ and $\Rvir=90-110\kpc$ for the five FIRE simulations. Spherical coordinates and velocities are defined relative to the halo center identified by AHF. 

Figure~\ref{fig:Plot_Number_5_FIRE_5Sims_Parameters_Variations_vs_Radius} compares the radial structure of the model to the $z=1.5$ snapshots of the five FIRE halos. The left panel shows the mean volume-weighted hydrogen number density profiles in FIRE, evaluated in $0.01\Rvir$-thick shells. The profiles are broadly consistent with the assumed density slope in the model of $\nhmean\propto r^{-2}$ (Section~\ref{s:density_model}). A best fit to the density profiles at $0.1\Rvir-\Rvir$ in the FIRE snapshots yields slopes in the range $-2.5$ to $-2.2$ and normalizations in the range $0.49<\fcgm<0.62$.

In the middle panel of Fig.~\ref{fig:Plot_Number_5_FIRE_5Sims_Parameters_Variations_vs_Radius} we test the assumption of $\sigmat=\vc$ in the model (eqn.~\ref{eq:sigmat expectation}). For FIRE, we follow the calculation of $\sigmat$ in \cite{Kakoly25} where
$\sigmat$ is the mass-weighted velocity dispersion in spherical coordinates:
\begin{equation}
\sigmat
=
\left(
\sigma_{r}^2
+
\sigma_\theta^2
+
\sigma_\phi^2
\right)^{1/2},
\end{equation}
with the variance in each coordinate calculated via
\begin{equation}
\sigma_j^2
=
\left\langle v_j^2 \right\rangle_\rho
-
\left\langle v_j \right\rangle_\rho^2.
\end{equation}
where $j\in\{r,\theta,\phi\}$ and $\langle\rangle_\rho$ denotes a mass-weighted average in a $0.01\Rvir$ thick shell. The figure shows that $\sigmat$ is within $20\%$ of $\vc$, supporting this assumption of our model.

The right panel in Fig.~\ref{fig:Plot_Number_5_FIRE_5Sims_Parameters_Variations_vs_Radius} shows the 
metallicity profiles in FIRE, again mass-weighted in $0.01\Rvir$-thick shells. A normalization of $0.3\zsun$ at $0.2\Rvir$ and slope of $\alpha_Z\approx-1$ provide a reasonable fit at $r>0.2\Rvir$, though the slope flattens at lower radii in FIRE. For context, in Appendix~\ref{app:fire_parameter_evolution} we show the redshift evolution of these FIRE-estimated quantities. 

Figure~\ref{fig:Plot_Number_6_Analytic_Model_vs_FIRE_m12i_Mass_Weighted_PDFs_nH_vs_T_Plus_CLOUDY} compares the density and thermal structure of the model to that in the \(z=1.5\) snapshot of FIRE-m12i at the four different radii noted on top. Assumed model parameters are $\fcgm=0.5$ and $b_t=0.8$. The top two rows show mass-weighted gas density distributions, with color indicating average $\log~T$ in each $0.06\,{\rm dex}$-wide density bin, while the bottom row shows the 2D $\nH-T$ distribution in FIRE versus the $T(\nH)$ relations of the model. For the shielding columns of the model we get from eqn.~(\ref{eq:NH_fid_l}) that
$\NHIatt=3.8\times10^{20},\,1.4\times10^{20},\,5.1\times10^{18}$, and $2.6\times10^{17}\,{\rm cm^{-2}}$
at the four different radii. The dashed red line plots $T(\nH)$ in the model assuming no self-shielding. A small fraction of the gas in FIRE has temperature below the plotted range, namely \(\sim10\%\) of the mass at \(0.1R_{\rm vir}\) and less than \(1\%\) at larger radii.

The two left columns in Fig.~\ref{fig:Plot_Number_6_Analytic_Model_vs_FIRE_m12i_Mass_Weighted_PDFs_nH_vs_T_Plus_CLOUDY} demonstrate that at small CGM radii the gas in FIRE spans a broad range of densities with a distribution similar in shape and width to the lognormal assumed in the model. Moreover, most of the gas in FIRE at these radii is cool with $T\lesssim10^4\K$, where the gas temperature is set by PIE conditions as assumed in the model. Only a minor mass fraction of $\sim2\%$ at $0.1\Rvir$, $\sim9\%$ at $0.2\Rvir$, and $\sim34\%$ at $0.4\Rvir$ has significantly higher temperatures of $>10^5\K$. In contrast, at $r=0.6\Rvir$ a dominant hot component and a double-peaked density distribution are apparent in FIRE, as expected from the common `multi-phase CGM' diagram (left panel of Fig.~\ref{fig:Plot_Number_1_Schematic_Comparison_Between_Two_Physical_Pictures_of_the_CGM}), consistent with previous results that at large radii the halo is thermally supported
\citep{Stern21A, Gurvich23}. The other four FIRE halos show properties similar to those of m12i. 

The bottom row of Fig.~\ref{fig:Plot_Number_6_Analytic_Model_vs_FIRE_m12i_Mass_Weighted_PDFs_nH_vs_T_Plus_CLOUDY} demonstrates a difference in the exact temperature of $T\sim10^4\K$ gas in FIRE versus that in the model, where temperatures in FIRE lie between temperatures in the model when self-shielding is included (solid red) and when it is excluded (dashed red). These differences likely reflect the distinct radiation fields and shielding prescriptions used in FIRE and in our model. In FIRE a local approximation is used for estimating self-shielding \citep[see discussion in][]{Stern21B}, and illumination is by the UVB from \cite{FaucherGiguere09} with contribution from local sources. In the model, we estimate self-shielding from the projected radial density distribution, assuming the UVB from \cite{Khaire2019} without contributions from local sources. For example, in FIRE, gas at $r=0.4\Rvir$ with $\nH\approx0.1\cm^{-3}$ has $T\approx4000\K$ due to self-shielding, while in the model the temperature is $\approx10^4\K$ at this density since self-shielding is negligible at this radius. Concerning the effect of local sources, \cite{Holguin24} showed that their contribution to ionizing photons in FIRE equals that of the UVB at $r=0.2\Rvir$, for $\sim 10^{11.5}\msun$ halos at \(1<z<2\). Accounting for this effect would shift the $\TPIE(\nH)$ relation in our model to higher densities, by a factor of about two at $r=0.2\Rvir$ and by a factor of about four at $r=0.1\Rvir$. A similar shift is expected for the $f_{\rm ion}(\nH)$ relations shown in Fig.~\ref{fig:Plot_Number_3_Analytic_Model_f_ion_vs_nH}. While these uncertainties are non-negligible, as is the effect of the comparable uncertainties in the UVB, they are small relative to the large spread of $\sim2\,{\rm dex}$ in density at a given radius predicted by our model (Fig.~\ref{fig:Plot_Number_2_Analytic_Model_nH_vs_r_Profile}), and thus have a small effect on predicted ion columns. 

Overall, Figs.~\ref{fig:Plot_Number_5_FIRE_5Sims_Parameters_Variations_vs_Radius} -- \ref{fig:Plot_Number_6_Analytic_Model_vs_FIRE_m12i_Mass_Weighted_PDFs_nH_vs_T_Plus_CLOUDY} demonstrate that the model captures the characteristic kinematics, densities, temperatures, and metallicities in the inner CGM simulated in FIRE at \(z=1.5\), while illustrating the breakdown of the predominantly cool CGM assumption at larger radii.

\section{COMPARISON TO DESI OBSERVATIONS}
\label{s:comparison_observations}

In this section we use the model presented in Section~\ref{s:model_structure} to predict mean equivalent widths of absorption lines as a function of impact parameter, and compare them to mean values in DESI observations. 

\subsection{Equivalent width calculation}
\label{s:W}

To convert the ion column density profile $N_{\rm ion}(R_\perp)$ into an equivalent width profile $W_\lambda(R_\perp)$, an estimate of the velocity width of the absorption line $b$ is needed. Given the relatively low spectral resolution of DESI, we approximate the unresolved velocity structure of the absorbing gas as a single absorption component with an effective width $b$.
The value of $b$ in the turbulence-dominated model depends on the velocity field along the line of sight, which has a dispersion of $\sigma_{\rm turb,1D}=\sigmat/\sqrt{3}$ for our approximation of isotropic turbulence. A given ion samples some fraction of this velocity field, depending on the gas densities that give rise to the relevant ion. We use the FIRE simulations to calibrate this relation between $b$ and $\sigma_{\rm turb,1D}$.
Specifically, we estimate $b$ for each ion via
\begin{equation}
b
=
\sqrt{2}f_b\,\sigma_{\rm turb,1D}
=
\sqrt{\frac{2}{3}}f_b\,v_{\rm vir}.
\label{eq:b_sigma_turb}
\end{equation}
where $f_b$ is the calibrated parameter and we used $\sigmat=v_{\rm vir}$ (eqn.~\ref{eq:sigmat expectation}). 

To calibrate $f_b$ we create $600$ mock \trident\ sightlines through five consecutive snapshots around $z=1.5$ of the five FIRE simulations, at $0.1<R_\perp/\Rvir<0.5$. For each ray and ion, we estimate $b$ using the second moment of the line-of-sight velocity, weighted by contribution to the ion column
\begin{equation}
b
=
\left[
2
\frac{
\sum_j dN_{{\rm ion},j}
\left(v_{{\rm los},j}-\bar{v}\right)^2
}{
\sum_j dN_{{\rm ion},j}
}
\right]^{1/2}~,
\label{eq:b_ion_weighted}
\end{equation}
where \(dN_{{\rm ion},j}=n_{{\rm ion},j}\,{\rm d}l_j\) is the ion column contributed by ray element \(j\), \(v_{{\rm los},j}\) is the element line-of-sight velocity relative to the halo rest frame, and $\bar{v}$ is the mean line-of-sight velocity
\begin{equation}
\bar{v}
=
\frac{
\sum_j dN_{{\rm ion},j}v_{{\rm los},j}
}{
\sum_j dN_{{\rm ion},j}
}~.
\label{eq:vbar_ion}
\end{equation}
Note that the value of $b$ from eqn.~(\ref{eq:b_ion_weighted}) approximates a potentially multicomponent velocity distribution with a single profile, and that we neglect thermal broadening since it is subdominant in the turbulence-dominated regime. The value of $f_b$ is then derived by dividing $b$ by $\sqrt{2}\,\sigma_{\rm turb,1D}=\sqrt{2/3}\vc$ (see eqn.~\ref{eq:sigmat expectation}). 

\begin{figure}
  \centering
  \includegraphics[width=\columnwidth, height=\textheight, keepaspectratio]{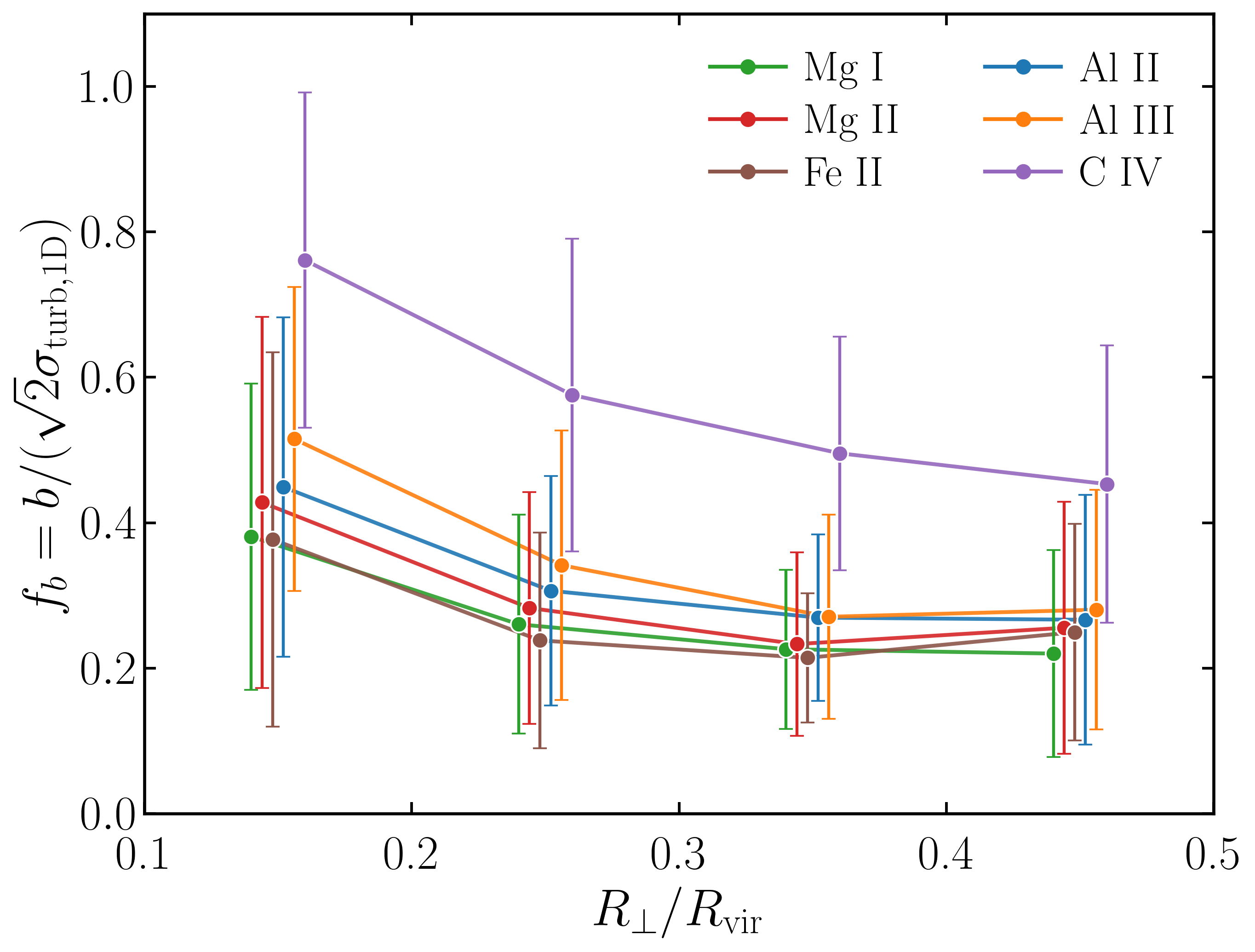}
  \caption{Ratio of absorption line width $b$ to 1D turbulent velocity, calculated for different ions and impact parameters using mock spectra through $z=1.5$ snapshots of the FIRE simulations. 
  Error bars show the mean and dispersion in four impact parameter bins, where each bin spans $0.1\Rvir$. The error bars are slightly offset along the horizontal axis for clarity. Note the higher $f_b$ in \ion{C}{iv} relative to low-ions, indicating a wider absorption profile, likely a result of \ion{C}{iv} tracing lower gas densities which are closer to the mean of the lognormal distribution.} \label{fig:Plot_Number_7_f_vel_vs_log_nH_Calibration_Using_FIRE_Trident}
\end{figure}

Figure~\ref{fig:Plot_Number_7_f_vel_vs_log_nH_Calibration_Using_FIRE_Trident} shows the mean \(f_b\) values we find in FIRE for \ion{Mg}{i}, \ion{Mg}{ii}, \ion{Fe}{ii}, \ion{Al}{ii}, \ion{Al}{iii}, and \ion{C}{iv}, in four impact parameter bins with a width of $0.1\Rvir$. The error bars show the \(1\sigma\) ray-to-ray scatter in each bin.
Note the higher $f_b$ in \ion{C}{iv} relative to low-ions, indicating that \ion{C}{iv} has a wider absorption profile, as commonly observed \citep[e.g.][]{Werk16}. In our model, this is likely a result of \ion{C}{iv} tracing lower gas densities that are closer to the mean of the lognormal distribution than the low ions (i.e., a smaller $s$), and thus \ion{C}{iv}-bearing gas has a larger spatial extent. Given standard velocity statistics of supersonic turbulence, a larger spatial extent implies a larger velocity spread and thus a larger $b$. We defer to future work a more detailed comparison between our turbulent CGM model and observed $b$ of different ions.

Fig.~\ref{fig:Plot_Number_7_f_vel_vs_log_nH_Calibration_Using_FIRE_Trident} also exhibits a trend where $f_b$ of a given ion decreases with increasing $R_\perp$. This is potentially also a result of ions being associated with a larger $s$ at larger radii, due to the decrease in mean density outward (see eqn.~\ref{eq:s_definition}). 

For simplicity, below we use a single value of $f_{b,{\rm CIV}}=0.6$, equal to the mean $f_b$ of \ion{C}{iv}\ over the four radial bins. For all other ions (Mg\,I-II,\ Al\,II-III,\ Fe\,II) we use another single value of $f_{b,\ {\rm low\,ions}}=0.3$, again equal to their mean $f_b$ over the four radial bins. The value of $b$ is then derived from eqn.~(\ref{eq:b_sigma_turb}).

With these values of $b$ and the ion columns derived above, equivalent width profiles $W_\lambda(R_\perp)$ are calculated using the standard curve-of-growth formalism \citep[e.g.][]{Draine11} and the relevant transition wavelength \(\lambda_0\) and oscillator strength \(f_{\rm lu}\) listed in Table~\ref{table:transitions}. The transition wavelengths and oscillator strengths are taken from the NIST Atomic Spectra Database \citep{NIST_ASD}. We emphasize that the only quantities calibrated from simulations in our model are the two velocity factors $f_{b,{\rm CIV}}$ and $f_{b,\ {\rm low\,ions}}$.

\begin{table}
\centering
\setlength{\tabcolsep}{12pt}
\begin{tabular}{cccc}
\hline
Ion & $\lambda_0$ [\AA] & $f_{\rm lu}$ & $\log\ ({\rm X}/{\rm H})_\odot$ \\
(1) & (2) & (3) & (4) \\
\hline
\ion{C}{iv} & 1548 & 0.19 & -3.57 \\ 
\ion{C}{iv} & 1550 & 0.09 & \ditto \\ 
\ion{Al}{ii} & 1670 & 1.77 & -5.55 \\ 
\ion{Al}{iii} & 1854 & 0.56 & \ditto \\ 
\ion{Al}{iii} & 1862 & 0.28 & \ditto \\ 
\ion{Fe}{ii} & 2586 & 0.07 & -4.50 \\ 
\ion{Fe}{ii} & 2600 & 0.24 & \ditto \\ 
\ion{Mg}{i} & 2852 & 1.80 & -4.40 \\
\ion{Mg}{ii} & 2796 & 0.61 & \ditto \\
\ion{Mg}{ii} & 2803 & 0.30 & \ditto \\
\hline
\end{tabular}
\caption{Transitions included in model prediction calculations. (1) Ion name; (2) rest-frame wavelength; (3) oscillator strength; (4) logarithmic element abundance relative to hydrogen for solar abundances.}
\label{table:transitions}
\end{table}

The curve of growth calculation allows estimating where each absorption feature transitions from the optically thin regime, where $W_\lambda$ mainly traces the ion column, to the saturated regime where $W_\lambda$ is mainly sensitive to kinematics. This is shown in Fig.~\ref{fig:Plot_Number_4_Analytic_Model_N_ion_vs_R_perp_Plus_CLOUDY}, where colored crosses mark the impact parameter at which each transition in Table~\ref{table:transitions} reaches unit optical depth at line center. Most observed transitions are in the saturated regime in the inner CGM, a result of the large cool gas columns spanning a broad range of densities in our model. The \ion{Al}{iii} lines remain unsaturated down to impact parameters of $0.15\Rvir$ and $0.2\Rvir$ for the 1862\AA\ and 1854\AA\ transitions, respectively, due to the low abundance of Aluminium and small oscillator strength. These lines thus provide the strongest constraints on total metal columns in the inner CGM. 

\subsection{DESI equivalent width measurements}

Model predictions are compared to equivalent-width measurements from \citet{Lan25}. The DESI sample is constructed from projected pairs of foreground emission line galaxies (ELGs) and background quasars, where we focus on ELGs with \(1.38<z_{\rm ELG}<1.62\) so the rest-frame UV absorption transitions listed in Table~\ref{table:transitions} fall within the DESI optical wavelength coverage. Background quasars are selected from the DESI quasar catalog, requiring a velocity separation \((z_{\rm QSO}-z_{\rm ELG})c/(1+z_{\rm ELG})>5000\,{\rm km\,s^{-1}}\) to avoid associated systems. The median redshift of the sample is $1.49$ with a $16-84$ percentile range of $1.42-1.57$, while the median foreground stellar mass is $10^{10.2}\msun$ with a $16-84$ percentile range of $10^{9.7}-10^{10.6}\msun$, corresponding to a median halo mass of $10^{11.9}\msun$ with a $16-84$ percentile range of $10^{11.6}-10^{12.1}\msun$
according to the stellar mass-halo mass relation from \citet{Behroozi2013}.
We note that DESI ELGs tend to form new stars somewhat more rapidly than main sequence galaxies at the same stellar mass and redshift, especially in galaxies below the median stellar mass of $10^{10.2}\msun$ (see bottom-right panel in Fig.~6 of \citealt{Lan24}).

To derive the mean $W_\lambda$ as a function of $R_\perp$, \citeauthor{Lan25}\ first obtain continuum-normalized spectra of individual background quasars, then combine them into mean composite spectra in bins of $R_\perp$, and finally fit the absorption features with Gaussian profiles. Errors are estimated by bootstrapping the sample 500 times. The values and uncertainties of the mean $W_\lambda$ measurements are shown in Figure~\ref{fig:Plot_Number_8_DESI_vs_Model_BestFit_EW_vs_R_perp}, and are also available in the Zenodo data release accompanying \cite{Lan25}\footnote{\url{https://zenodo.org/records/21913506}}. The mean equivalent width of \ion{Mg}{ii} $(2796+2803)$ is 4\AA\ at $R_\perp=0.2\Rvir$, somewhat higher than 2.5\AA\ found by \cite{Cherrey25} in the MEGAFLOW survey at $z=0.9$ and the same impact parameter (see compilation of $W_{\rm MgII}$ measurements in table 3 of \citealt{Kakoly25}). This may indicate a mild redshift trend or some other difference between the selection of these samples.

\subsection{Comparison of model predictions with DESI data}
\label{s:desi_fitting_setup}

\begin{table}
\centering
\setlength{\tabcolsep}{10pt}
\renewcommand{\arraystretch}{1.15}
\begin{tabular}{ccc}
\hline
\hline
Parameter & Prior interval or value & Posterior \\
\hline
\hline
\multicolumn{3}{l}{\textit{free parameters}} \\
\(f_{\rm CGM}\)
& \([0.02,1]\) & $0.47^{+0.28}_{-0.17}$\\

\(Z(0.2R_{\rm vir})\, [{\rm Z}_\odot]\)
& \([0.01,2]\) & $0.44^{+0.22}_{-0.16}$ \\

\(\alpha_Z\)
& \([-2,0]\) & $-1.45^{+0.37}_{-0.31}$\\

\(b_{\rm t}\)
& \([1/3,1]\) & $0.74^{+0.19}_{-0.25}$ \\

\hline
\multicolumn{3}{l}{\textit{fixed parameters}} \\
$M_{\rm halo}\,[\msun]$ & $10^{11.9}$ \\
$z$ & 1.5 \\
$\Rvir\,[{\rm kpc}]$ & $120$ \\
\(\sigmat,\ v_{\rm vir}\, [\kms]\)
& \(170\) \\
\(\mathcal{M}\)
& \(11\) \\
mean density slope
& \(-2\) \\
\(f_{b,\ \mathrm{Mg\,I-II,\ Al\,II-III,\ Fe\,II}}\)
& \(0.3\) \\
\(f_{b,\mathrm{C\,IV}}\)
& \(0.6\) \\

\hline
\end{tabular}
\caption{Model parameters. Top rows show prior intervals and posterior values of the free parameters fit with MCMC. Bottom rows list halo parameters, fixed to the median values of the DESI sample, and other parameters which are fixed in the model. Calibration based on FIRE simulations is done only for the two $f_b$ parameters. }
\label{table:mcmc_priors}
\end{table}

\begin{figure*}
  \centering
  \includegraphics[width=\textwidth, height=0.89\textheight, keepaspectratio]{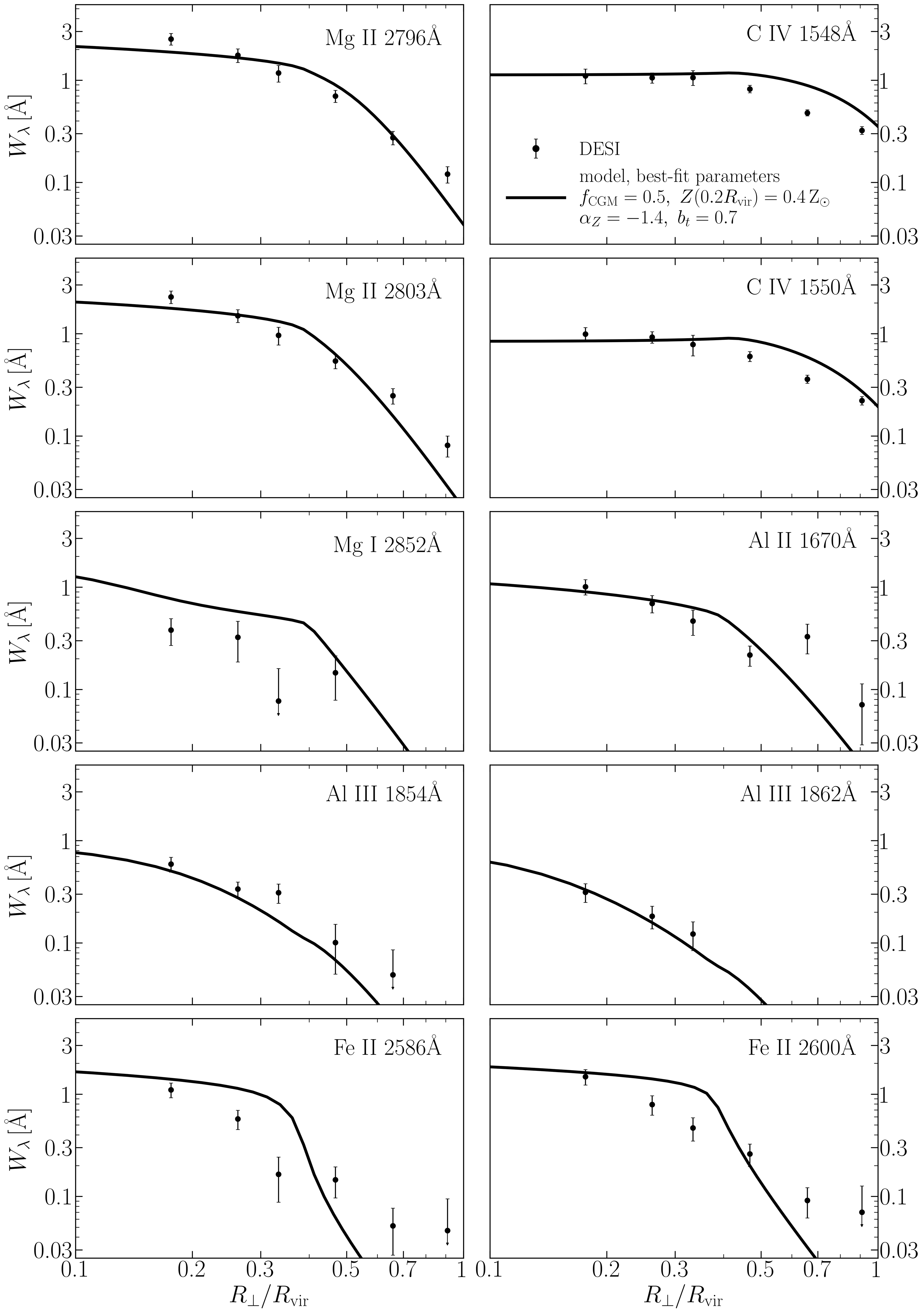}
  \caption{Comparison of the turbulence-dominated CGM model with mean DESI measurements of UV absorption around $M_\star\approx10^{10.2}\msun$ emission line galaxies at $z=1.5$ (from \citealt{Lan25}). The four model parameters are fit using MCMC and noted in the top-right panel. The model curves broadly reproduce the observed equivalent widths at $R_\perp<0.5\Rvir$, supporting the validity of the model at these radii.} \label{fig:Plot_Number_8_DESI_vs_Model_BestFit_EW_vs_R_perp} 
\end{figure*}

\begin{figure}
  \centering
  \includegraphics[width=\columnwidth, height=\textheight, keepaspectratio]{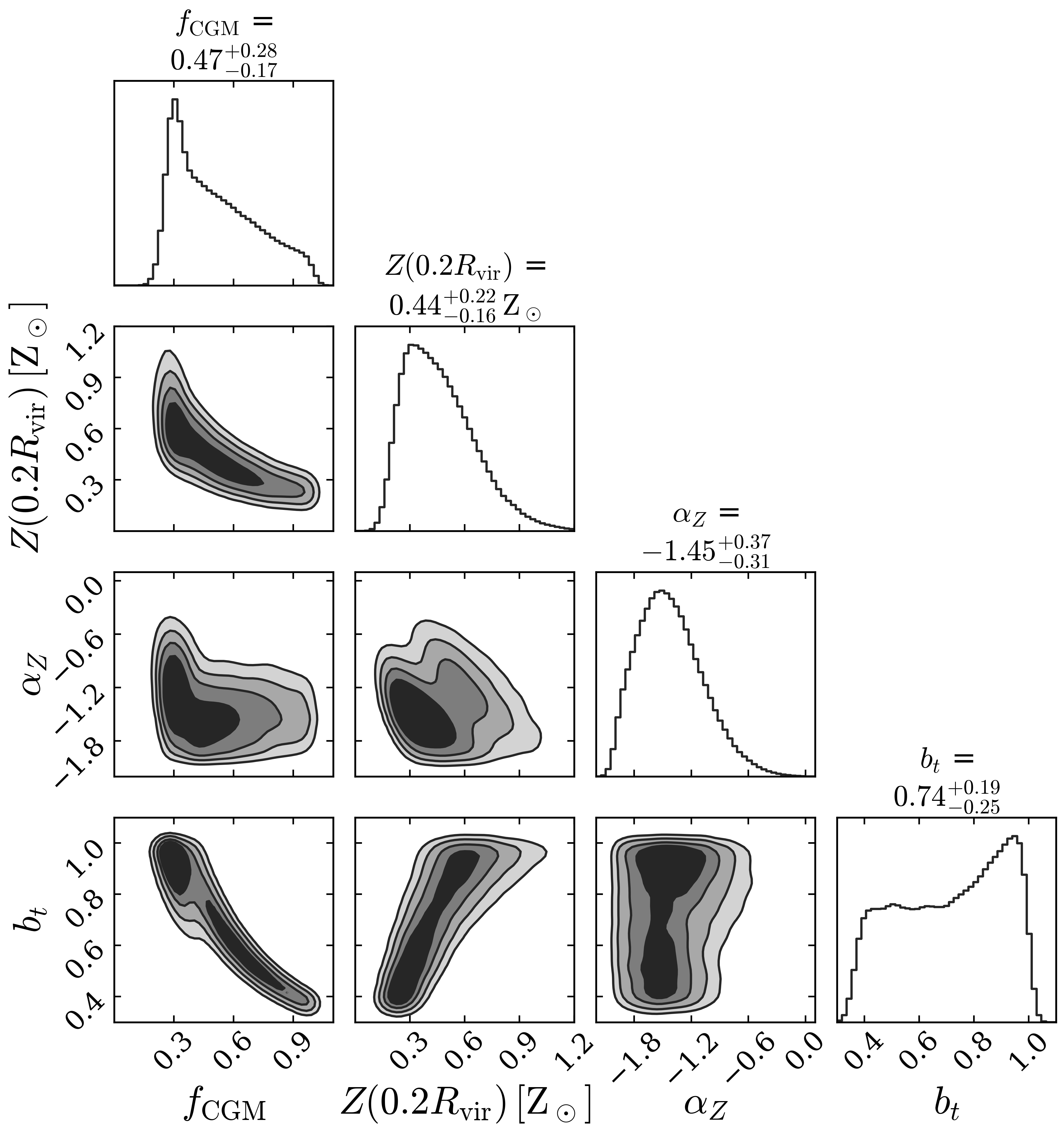}
  \caption{Posterior distribution of the four model parameters fit to DESI measurements. 
  The parameters are the CGM mass in units of the halo baryon budget, gas metallicity normalization and slope, and turbulent parameter $b_t$ which relates density statistics to turbulent Mach number (eqn.~\ref{eq:sigma_s_new}). The contours enclose 39, 68, 86, and 95\% of the posterior probability. Panel titles note the best fit value and $16-84\%$ posterior range.} \label{fig:Plot_Number_9_MCMC_Fit_Corner_Plot_Model_Parameters}
\end{figure}

We use an MCMC analysis to find the best-fit model parameters to the DESI data, using DESI measurements over \(0.1\leq R_\perp/R_{\rm vir}\leq 0.5\), corresponding to where the turbulence-dominated regime likely applies. 
For the model we adopt the same \(M_{\rm vir}=10^{11.9}\,{\rm M_\odot}\) and $z=1.5$ as the median values of the observational sample, resulting in \(R_{\rm vir}=120\,{\rm kpc}\) and \(\sigmat=v_{\rm vir}=170\kms\). The four free parameters which enter the best-fit procedure are
\(Z(0.2R_{\rm vir})\), \(\alpha_Z\), \(f_{\rm CGM}\), and \(b_{\rm t}\).
The likelihood is evaluated based on the squared residuals between the model and data in \(\log W_\lambda\), weighted by their uncertainties, so that fractional deviations in equivalent width are weighted approximately uniformly across weak and strong transitions. We add an error floor of \(0.08\,{\rm dex}\), corresponding to a fractional uncertainty of \(20\%\), to prevent data points with small formal errors from dominating the fit and to account for systematic uncertainties from continuum placement and stacking. All 39 data points ($3-4$ impact parameter bins for each of the ten measured transitions) are given equal weights.
The posterior distribution is sampled using the affine-invariant ensemble sampler implemented in \textsc{emcee} \citep{ForemanMackey13}, with 64 walkers. We discard the first 1200 steps and retain every tenth subsequent sample. The assumed priors on the free parameters are listed in Table~\ref{table:mcmc_priors}. The best-fit $W_\lambda$ profiles are compared to the data in Fig.~\ref{fig:Plot_Number_8_DESI_vs_Model_BestFit_EW_vs_R_perp}. The posterior distributions are plotted in Figure~\ref{fig:Plot_Number_9_MCMC_Fit_Corner_Plot_Model_Parameters} and listed in Table~\ref{table:mcmc_priors}. We tested both the numerical convergence of the forward model and the sampling convergence of the MCMC. For the main MCMC, we repeated the full analysis after doubling both the number of line-of-sight integration cells and the number of sampling points used to integrate over the density PDF. The resulting posterior is essentially unchanged, with the largest shift in any posterior median being only \(0.02\sigma\). We also extended the MCMC chain from 6000 to 12000 steps, again finding essentially unchanged posterior constraints. We therefore adopt the 12000-step result for Figure~\ref{fig:Plot_Number_9_MCMC_Fit_Corner_Plot_Model_Parameters}.

Figure~\ref{fig:Plot_Number_8_DESI_vs_Model_BestFit_EW_vs_R_perp} shows that the best fit reproduces the observational data well over the fitted range of $0.1-0.5\Rvir$, for best-fit parameters which are well motivated physically: $\fcgm=0.3-0.75$, which is of order unity as expected, $Z(0.2\Rvir)$ is $0.3-0.7\zsun$ comparable to the observed ISM metallicities of $0.5-0.8\zsun$ at this mass and redshift \citep{Topping21}, and $b_t=0.7$ which is comparable to the FIRE value of $0.8$. The good fit thus supports our interpretation that strong UV absorption in the inner CGM arises from a predominantly cool, supersonically turbulent medium. Fig.~\ref{fig:Plot_Number_8_DESI_vs_Model_BestFit_EW_vs_R_perp} also shows that at larger radii the best-fit tends to over-predict the observed \ion{C}{iv}. 

Fig.~\ref{fig:Plot_Number_9_MCMC_Fit_Corner_Plot_Model_Parameters} shows a corner plot of the MCMC fit. Several parameter covariances seen in the figure are expected from their effects on the predicted ion columns. The metallicity normalization and \(f_{\rm CGM}\) are partially degenerate because increasing either parameter generally increases the metal column densities. The degeneracy is however not complete since changing $\fcgm$ also affects the gas density and ionization level, while changing the metallicity does not. The turbulent driving parameter \(b_{\rm t}\) affects the width of the density PDF and therefore the amount of gas occupying the density ranges traced by the observed ions, producing covariances with \(f_{\rm CGM}\).

\subsection{Sensitivity of \texorpdfstring{$W_\lambda$}{Wlambda} profiles to model parameters}
\label{s:parameter_dependence}

\begin{figure*}
  \centering
  \includegraphics[width=\textwidth, height=\textheight, keepaspectratio]{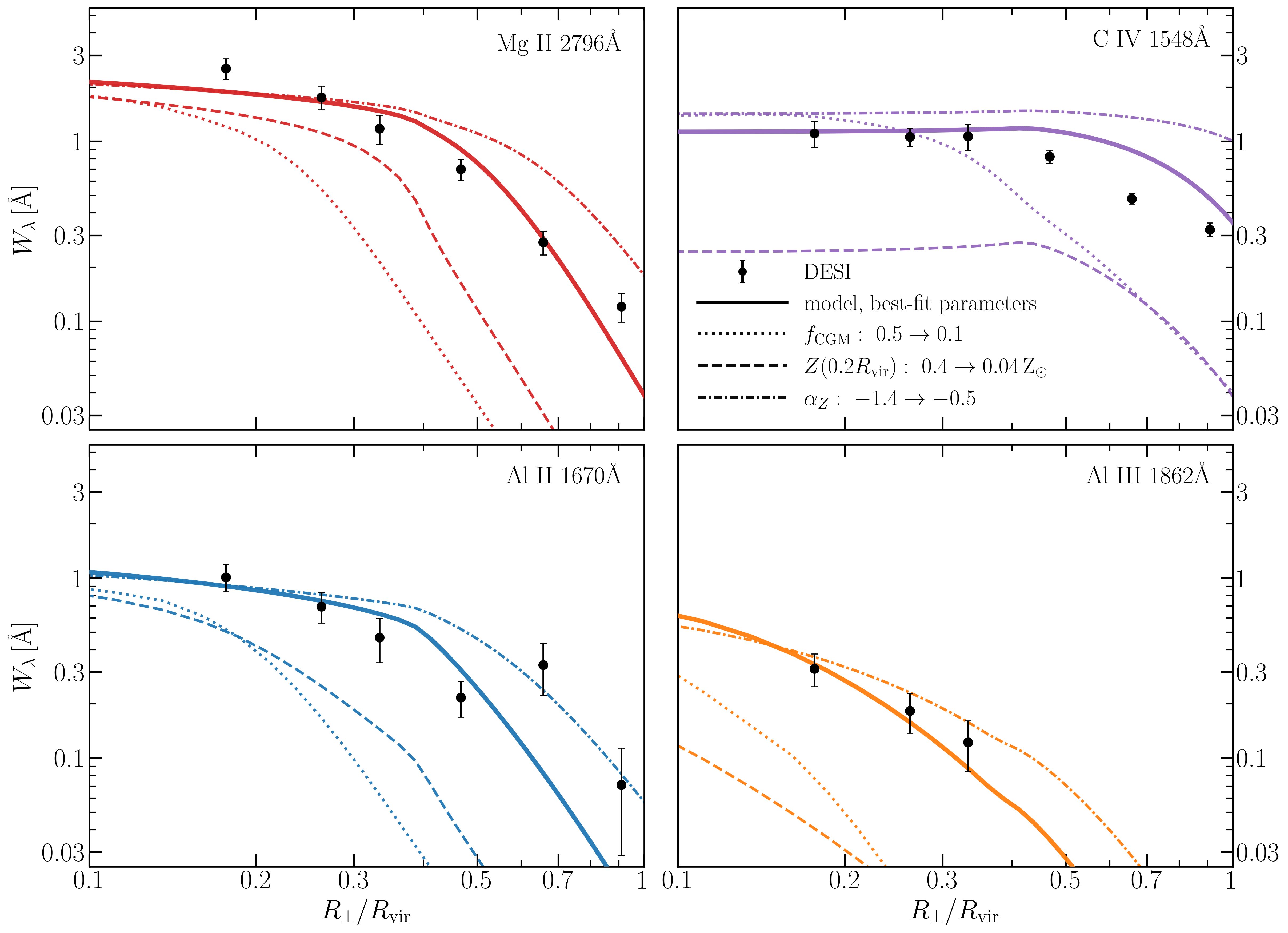}
  \caption{Sensitivity of the predicted absorption equivalent width profiles to model parameters. Each panel shows a different UV absorption feature, with the thick solid curves showing the best-fit model from Fig.~\ref{fig:Plot_Number_8_DESI_vs_Model_BestFit_EW_vs_R_perp} and the other curves showing the effect of varying one parameter as indicated in the legend. Black error bars show the mean DESI measurements. Note that the \ion{Al}{iii}~1862 observations (bottom-right) are strongly underpredicted for low $\fcgm$ or low $Z(0.2\Rvir)$.} \label{fig:Plot_Number_10_Model_True_Free_Parameter_Variations_W_vs_R_perp} 
\end{figure*}

Figure~\ref{fig:Plot_Number_10_Model_True_Free_Parameter_Variations_W_vs_R_perp} examines how varying free parameters of the model affects the predicted equivalent width profiles. The thick solid curves plot the best fit model shown also in Fig.~\ref{fig:Plot_Number_8_DESI_vs_Model_BestFit_EW_vs_R_perp}, while the other curves vary one parameter at a time relative to this reference model. 
Lowering \(f_{\rm CGM}\) or $Z$ below their best-fit values decreases the predicted equivalent widths, with \ion{Al}{iii}~1862 exhibiting the strongest discrepancy between the data and models with low \(f_{\rm CGM}\) or $Z$. The strong response of \ion{Al}{iii}~1862 follows from its relatively weak saturation (Fig.~\ref{fig:Plot_Number_4_Analytic_Model_N_ion_vs_R_perp_Plus_CLOUDY}), which makes this transition particularly sensitive to changes in ion column. In contrast, changing $\alpha_Z$ from its best-fit value of $-1.4$ to $-0.5$ has little effect, mildly increasing predicted equivalent widths at large radii.

\begin{figure*}
  \centering
  \includegraphics[width=\textwidth, height=\textheight, keepaspectratio]{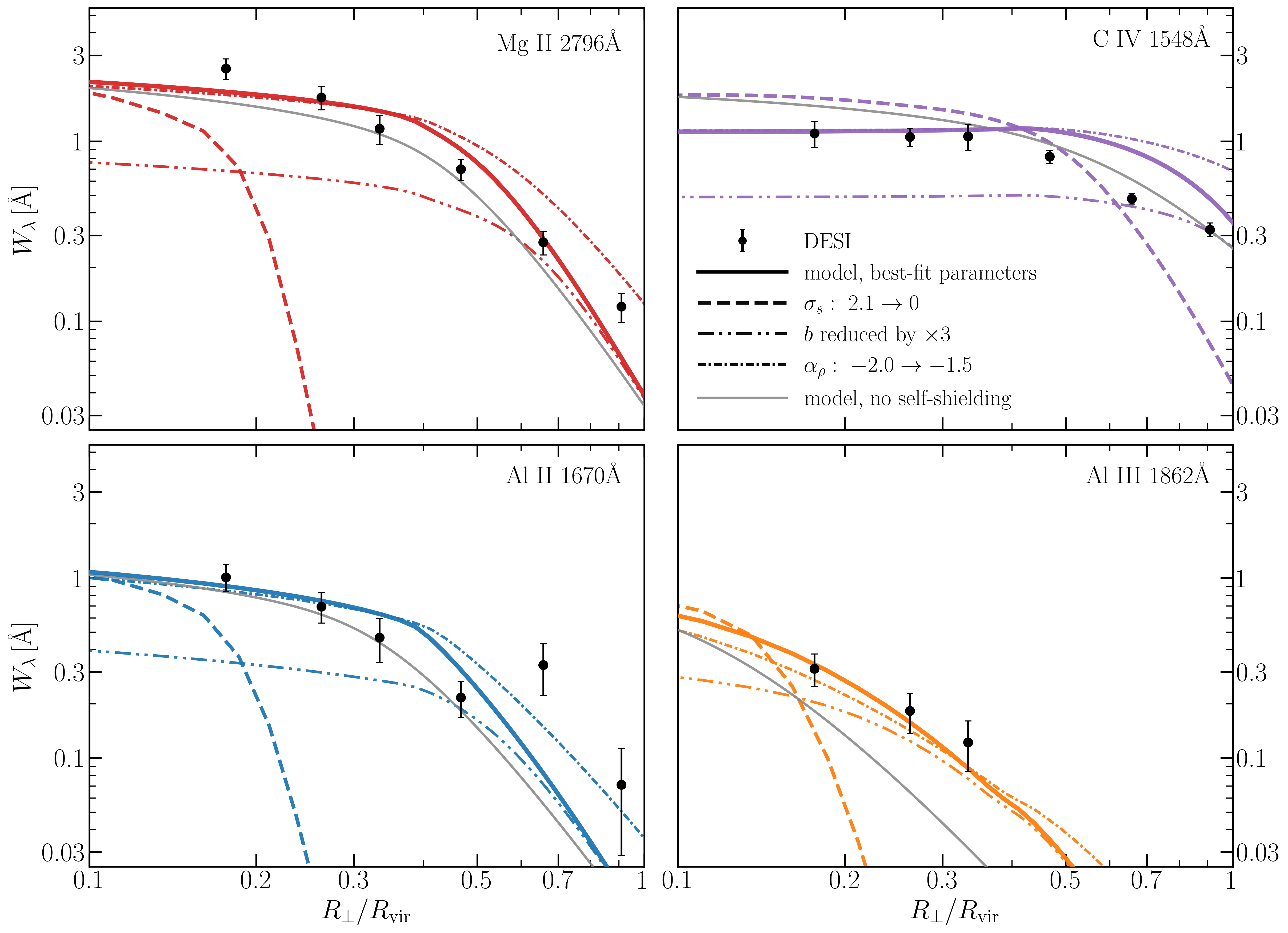}
  \caption{Sensitivity of the predicted equivalent width profiles to model assumptions. Each panel shows a different UV absorption feature, with the thick solid curves showing the best-fit model from Fig.~\ref{fig:Plot_Number_8_DESI_vs_Model_BestFit_EW_vs_R_perp} and the other curves showing the effect of varying one assumption as indicated in the legend. These variations include, from top to bottom in the legend, removing the lognormal density distribution, decreasing the absorption line width relative to eqn.~(\ref{eq:b_sigma_turb}), changing the density slope, and neglecting self-shielding in the ion fraction calculation. Black error bars show mean DESI measurements. Note that removing the density dispersion (dashed line) underpredicts the low ions at $0.3-0.5\Rvir$, while reducing $b$ (dash-dot-dot) underpredicts $W_\lambda$ at small impact parameters.} \label{fig:Plot_Number_11_Model_Dynamics_and_Nuisance_Variations_W_vs_R_perp} 
\end{figure*}

Figure~\ref{fig:Plot_Number_11_Model_Dynamics_and_Nuisance_Variations_W_vs_R_perp} examines how relaxing assumptions of our model affects the predicted $W_\lambda$. 
Removing the density spread at each radius (dashed) makes the low-ion profiles substantially steeper and strongly suppresses their equivalent widths at larger impact parameters. This follows because without the density spread there is no high-density tail which can produce low-ion absorption at large radii. Reducing the line width $b$ from $\sqrt{2/3}f_b\vc$ (eqn.~\ref{eq:b_sigma_turb}) to a third of this value (dash-dot-dot) lowers the predicted equivalent widths across the different ions, with the strongest discrepancies at small $R_\perp$. This is expected because the transitions are most saturated at small radii so their equivalent widths are particularly sensitive to line width. Making the density profile flatter, with an index of $-1.5$ instead of $-2$ (dash-dotted line), slightly increases the equivalent widths at larger radii and produces shallower radial profiles. Finally, neglecting self-shielding (thin gray line) produces only modest changes over the fitted radial range. This suggests that predicted $W_\lambda$ are only weakly sensitive to the details of the self-shielding approximation.

\section{DISCUSSION}
\label{s:discussion}

In this work we developed a physical model for UV absorption by a cool, turbulence-dominated CGM, tested its underlying assumptions against FIRE cosmological simulations, and confronted its predictions with UV absorption measurements in DESI spectra around \(z\approx1.5\) galaxies. We discuss the implications of our results for CGM properties in sections~\ref{s:robustness}--\ref{s:metals}. 
In section~\ref{s:physical_interpretation} we connect our results to previous indications in the literature that cool gas dominates in the inner CGM, and to the process of `hot halo formation' predicted since the 1970s. In section~\ref{s:desi_comparison} we compare the UV absorption predictions in the idealized model with those from mock sightlines through FIRE simulations.

\subsection{Implications for the CGM mass budget}\label{s:robustness}

Despite its relative simplicity, the turbulence-dominated CGM model presented in this work reproduces the trends and amplitudes of observed equivalent-width profiles over $0.1\lesssim R_\perp/\Rvir\lesssim0.5$ in DESI (Fig.~\ref{fig:Plot_Number_8_DESI_vs_Model_BestFit_EW_vs_R_perp}). The model accounts for absorption profiles of six ions spanning different ionization states, using a single density distribution and metallicity profile, and a turbulent velocity scale based on the halo potential that sets the broadening of the absorption lines. 
Although the model has four free parameters, their best-fit values are physically plausible, which supports the validity of the underlying physical assumptions of the model. The CGM mass is of order unity of the halo baryon budget ($\fcgm\approx0.5$), the inner CGM metallicity of $Z(0.2\Rvir)\sim0.3-0.7\zsun$ is comparable to the central galaxy ISM metallicity of $0.5-0.8\zsun$ at this mass and redshift \citep{Topping21}, and $b_t\approx0.7$ is close to the $b_t=0.8$ inferred from simulated density distributions in FIRE (\citealt{Kakoly25, Sun26}, Fig.~\ref{fig:Plot_Number_6_Analytic_Model_vs_FIRE_m12i_Mass_Weighted_PDFs_nH_vs_T_Plus_CLOUDY} above).

The inferred gas mass has important implications for the halo baryon census. The best-fit range of $\fcgm=0.3$ -- $0.75$, together with approximately $0.12$ of the halo baryon budget in stars and $0.14$ in molecular ISM gas at this mass and redshift \citep{Tacconi18}, corresponds to $0.6$ -- $1$ times the halo baryon budget. 
This accounting is conditional on extrapolating the density profile inferred from the inner CGM to $0.5<r/\Rvir<1$, which for the assumed $\nhmean\propto r^{-2}$ profile contains half the mass. Assuming a flatter outer profile at outer CGM radii instead, as may be expected if thermal support is significant there, would imply a larger total CGM mass and a baryon fraction more strongly constrained to be close to unity. We emphasize that our $\fcgm$ constraint is independent of the temperature of gas at $>0.5\Rvir$, since the density normalization at inner CGM radii is set by the weight of the overlying gas, regardless of gas temperature. Our results thus favor substantial baryon retention in $\sim10^{12}\msun$ halos of star-forming DESI galaxies at $z=1.5$, and limit the degree of baryon depletion by feedback at earlier epochs.

To demonstrate the robustness of the best-fit $\fcgm$ value, we can also estimate it directly from the observed $W_{1862}$, which is on the optically thin part of the curve-of-growth down to $R_\perp=0.18\Rvir$ due to the low abundance of Aluminum. Using the optically-thin approximation for the curve of growth with the line parameters from Table~\ref{table:transitions}, the hydrogen column implied by $W_{1862}=0.3$\AA\ observed at $R_\perp=0.2\Rvir$ (Fig.~\ref{fig:Plot_Number_8_DESI_vs_Model_BestFit_EW_vs_R_perp}) is 
\begin{equation}\label{eq:AlIII}
N_{\rm H}(0.2\Rvir)>2.5\times10^{20}
\left(\frac{W_{1862}}{0.3{\text{\AA}}}\right)
\left(\frac{Z}{0.5\zsun}\right)^{-1}
\cm^{-2}
\end{equation}
where the lower limit is because we assumed the maximum ion fraction $f_{\rm Al\,III}=0.1$ under PIE conditions (Fig.~\ref{fig:Plot_Number_3_Analytic_Model_f_ion_vs_nH}). Together with eqn.~(\ref{eq:NH}), eqn.~(\ref{eq:AlIII}) implies $\fcgm>0.25(Z/0.5\zsun)^{-1}$. A value of $\fcgm$ comparable to unity is thus directly suggested by the observed Aluminum absorption, regardless of specific model assumptions. 

The inferred $\fcgm=0.3-0.75$ can be compared with independent empirical constraints. \cite{Hadzhiyska26} recently inferred $\fcgm=0.25-0.65$ within $\Rvir$ for DESI ELGs at $0.8<z<1.6$, based on measurements of the kinetic Sunyaev-Zeldovich (kSZ) effect with the Atacama Cosmology Telescope (ACT). This constraint is consistent with, and entirely independent of the value of $\fcgm$ derived herein, albeit  on the $z>1.4$ subset of DESI ELGs. The agreement between the two estimates further supports our results.

The value of $\fcgm$ inferred from our analysis is also consistent with the values of $0.5-0.6$ found in the FIRE galaxies discussed above (see Table~\ref{table:FIRE} and \citealt{hafen19}). Our inferred baryon retention fractions of $0.6-1$ (which include CGM, stars, and ISM) are consistent with those measured in $10^{12}\msun$ halos in the IllustrisTNG, EAGLE, and SIMBA simulations, albeit at a somewhat higher redshift of $2$ (see fig. D1 in \citealt{Wright24}). 

Note also that the high baryon retention fractions of $0.6-1$ we infer for DESI ELGs at $z=1.5$ suggest that the $\sim 100\msun\,{\rm yr}^{-1}$ galaxy outflows observed in luminous blue galaxies at $z\sim2$ \citep{Steidel10, Genzel11, Newman12, Liou26} do not permanently escape the halo, to the extent that these two samples trace similar galaxies at different times. This follows since a $\sim 100\msun\,{\rm yr}^{-1}$ outflow from the halo acting over $1-2\,{\rm Gyr}$ would significantly deplete the $\approx10^{11}\msun$ baryon budget of $10^{12}\msun$ halos.

\subsection{Implications for CGM metals}\label{s:metals}

Our inferred order-unity $\fcgm$ assumes solar relative abundance ratios of Aluminum. This result thus also suggests Aluminum is not significantly depleted onto dust grains in the CGM of DESI galaxies. If aluminum was substantially depleted, e.g.~by 99.99\% as observed in the cold ISM \citep[e.g.][]{Draine11}, we would derive an unphysical $f_{\rm cgm}\gg 1$. Aluminum depletion of order 50\%\ is however still allowed given the uncertainties, so our results do not rule out the existence of dust grains in the CGM. 

The inferred inner CGM metallicity of $Z(0.2\Rvir)\approx 0.3-0.7\zsun$ is consistent with the ISM metallicity of $0.5-0.8\zsun$ inferred from the mass-metallicity relation at the median stellar mass and redshift of the observational sample \citep{Topping21}.
This similarity suggests substantial exchange and mixing between the ISM and inner CGM, as expected in the turbulence-dominated regime where strong inflows and outflows redistribute enriched material. This similarity between the ISM and inner CGM metallicities is also evident in FIRE during the turbulent phase, while the ISM and CGM metallicities diverge after a hot inner CGM forms and outflows subside \citep{Muratov17, Angles17, Stern21A, Stern21B}. We thus view the inferred metallicity as additional supporting evidence for a turbulence-dominated CGM at this epoch. 

We note also that the total metal mass at $0.1-0.5\Rvir$ implied by our results is $1.1\cdot10^8\msun$, comparable to the molecular ISM metal mass of \(\sim(1.2-1.9)\cdot10^8\msun\) implied by the molecular mass from \cite{Tacconi18} and the ISM metallicity noted above. 

\subsection{The sub-dominance of a thermally-supported hot phase in the inner CGM}
\label{s:physical_interpretation}

Since the UV-absorbing gas, stars, and molecular gas already account for 60--100\% of the halo baryon budget as discussed in Section~\ref{s:robustness}, any unmodelled hot component in the inner CGM can contain at most a mass comparable to that of the cool gas, and substantially less toward the upper end of this range. The lack of a dominant thermally-supported hot component is also suggested by the line broadening comparable to $\vc$ required to reproduce the observed equivalent widths, which implies substantial turbulent pressure that can support the gas against gravity without requiring additional thermal support (eqn.~\ref{eq:momentum_eq turb}). A significant hot CGM component would also tend to compress the cool gas, thus altering its density distribution relative to our model. Our results thus provide observational support that the hot phase is subdominant in the inner CGM of blue $\sim10^{10}\msun$ galaxies at $z\approx1.5$. This provides observational evidence for the `hot halo formation' process predicted since the late 1970s \citep{silk77,rees77, White78, Birnboim03, keres05, Fielding17}, and specifically supports `inner CGM virialization', in which the hot CGM forms from the outside in, so the $z\gtrsim1$ progenitors of Milky Way-like galaxies have predominantly cool inner CGMs \citep{Stern21A, Stern21B, Gurvich23, Kakoly25}.

The DESI measurements mentioned above add to previous observational evidence that cool $\sim10^4\K$ gas constitutes a substantial fraction of the gas in the inner CGM, both around star-forming galaxies at $z\sim2$ \citep{Steidel10} and around $\sim L^*$ galaxies at low redshift \citep{Werk14, Prochaska17}. These observations have posed a challenge for cosmological simulations, which have often underpredicted observed column densities and covering fractions of neutral hydrogen and low-ionization metal species \citep{FaucherGiguere11b, Hummels13, Fumagalli14, Liang16, Ford16}. Several studies have attributed this discrepancy to insufficient numerical resolution in the CGM \citep{Hummels19,vandeVoort19}, though other studies argued that increased resolution primarily affects the small-scale structure, with relatively little systematic effect on total cool gas mass \citep{Peeples19, Suresh19, Ramesh24}. 
Stellar feedback has also been shown to increase \ion{H}{i} covering fractions through galactic outflows \citep{FaucherGiguere15,FaucherGiguere16}.
Another proposed explanation for the large observed cool gas fractions is that cosmic ray pressure dominates over thermal pressure in the CGM \citep{Ji20}, though this result depends on the uncertain transport properties of cosmic rays. In the interpretation favored here, the predominance of cool gas in the inner CGM of $\sim10^{12}\msun$ halos at $z\gtrsim 0.3$ is instead a consequence of the short cooling time of virial-temperature gas relative to the local free-fall time, which precludes the formation of a stable, thermally-supported hot atmosphere.

\subsection{Comparison to equivalent widths predicted by FIRE simulations}
\label{s:desi_comparison}

\begin{figure*}
  \centering
  \includegraphics[width=\textwidth, height=0.89\textheight, keepaspectratio]{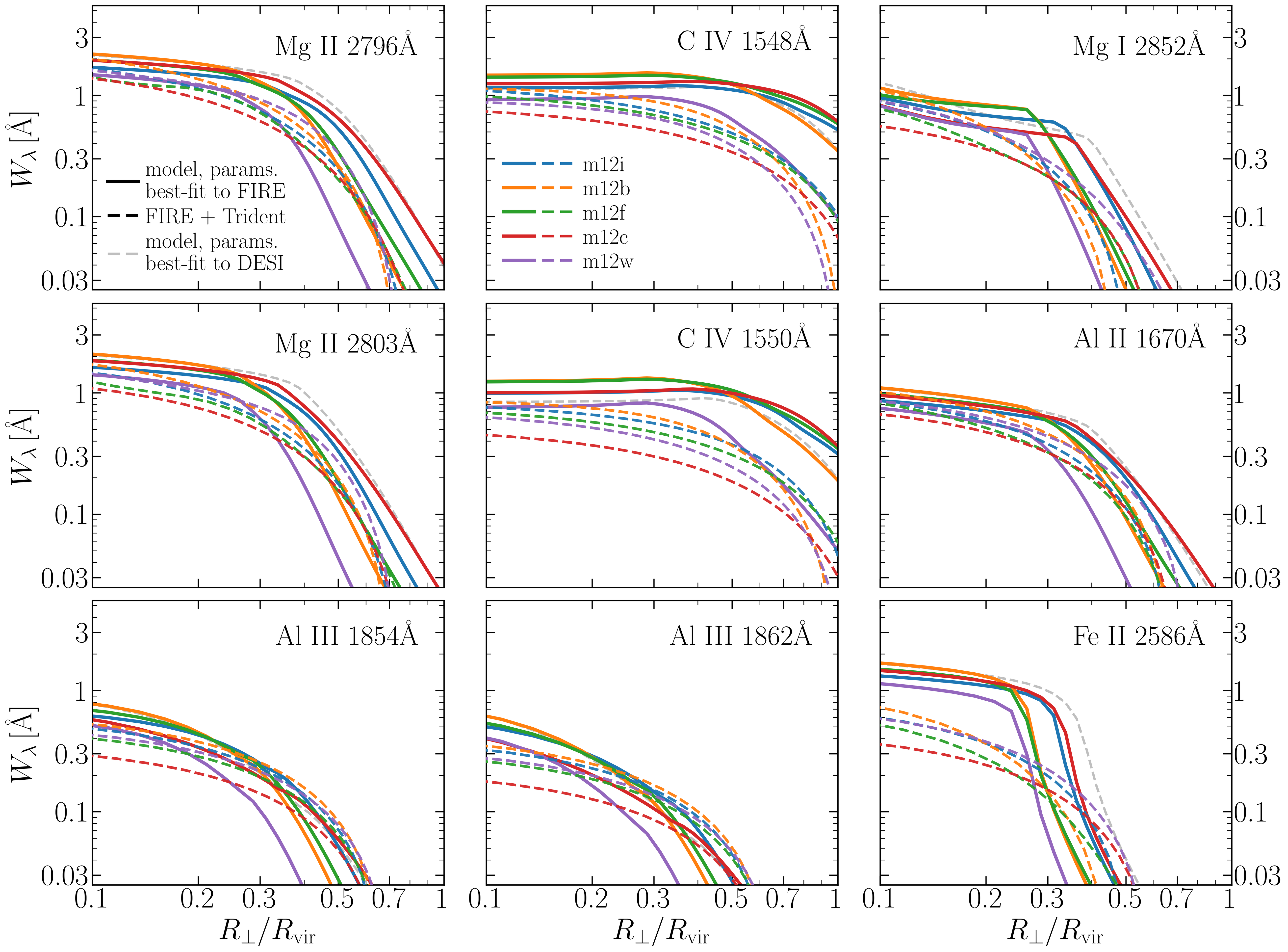}
  \caption{Comparison of equivalent width profiles predicted by \trident\ mock spectra through five FIRE simulations (dashed colored lines), with equivalent widths predicted by the model with free parameters fit to the same FIRE simulations (solid colored lines). For each simulation, the solid and dashed curves are shown in the same color. The model best-fit to the DESI measurements is shown for reference (light gray dashed line). Note the small differences between FIRE and the model in most ions at $R_\perp<0.5\Rvir$, where the assumptions of the model are realized in FIRE, in contrast with larger differences at $R_\perp>0.5\Rvir$ (mainly in \ion{C}{iv}) in which the FIRE simulations have a significant hot component (Fig.~\ref{fig:Plot_Number_6_Analytic_Model_vs_FIRE_m12i_Mass_Weighted_PDFs_nH_vs_T_Plus_CLOUDY}).}\label{fig:Plot_Number_12_FIRE_Trident_vs_Model_EW_vs_R_perp} 
\end{figure*}

Figure~\ref{fig:Plot_Number_12_FIRE_Trident_vs_Model_EW_vs_R_perp} compares the equivalent-width profiles predicted by the turbulence-dominated model with those obtained from mock sightlines through the FIRE simulations. 
Dashed colored curves show mean equivalent width profiles in FIRE, derived by generating 600 synthetic spectra with \trident\ for each halo spanning \(0.05\leq R_\perp/R_{\rm vir}\leq2.0\) and five consecutive snapshots around \(z=1.5\).
Solid colored curves show the corresponding predicted profiles of the idealized model. To focus on the inherent differences between FIRE and the model rather than differences resulting from different model parameters, we assume $b_t=0.8$ and the halo-specific values of $\fcgm$, $Z(0.2\Rvir)$ and $\alpha_Z$ listed in Table~\ref{table:FIRE}. These values are obtained by fitting the density and metallicity profiles in each of the five FIRE halos (see Fig.~\ref{fig:Plot_Number_5_FIRE_5Sims_Parameters_Variations_vs_Radius}). 

\begin{table}
\centering
\setlength{\tabcolsep}{10pt}
\renewcommand{\arraystretch}{1.15}
\begin{tabular}{lccc}
\hline
Simulation &
$f_{\rm CGM}$ &
$Z(0.2R_{\rm vir})/{\rm Z_\odot}$ &
$\alpha_Z$ \\
\hline
m12i & 0.62 & 0.35 & $-0.64$ \\
m12b & 0.49 & 0.42 & $-0.80$ \\
m12f & 0.49 & 0.37 & $-0.49$ \\
m12c & 0.61 & 0.22 & $-0.68$ \\
m12w & 0.59 & 0.26 & $-0.82$ \\
\hline
\end{tabular}
\caption{Model parameters obtained by fitting the density and metallicity
profiles of the five FIRE halos at $z=1.5$, used when calculating model equivalent width predictions shown
in Fig.~\ref{fig:Plot_Number_12_FIRE_Trident_vs_Model_EW_vs_R_perp}.}
\label{table:FIRE}
\end{table}

Fig.~\ref{fig:Plot_Number_12_FIRE_Trident_vs_Model_EW_vs_R_perp} demonstrates that FIRE-based predictions tend to be somewhat lower than the corresponding model predictions. For most ions the difference is a factor of $\lesssim2$ at $R_\perp<0.5\Rvir$, with the largest difference of $\lesssim3$ in the \ion{Fe}{ii} transition. At larger impact parameters the model predictions can be significantly larger than in FIRE, as expected since in the model all gas is cool while in FIRE hot gas dominates at these radii (see Fig.~\ref{fig:Plot_Number_6_Analytic_Model_vs_FIRE_m12i_Mass_Weighted_PDFs_nH_vs_T_Plus_CLOUDY}). Hot gas is highly ionized and thus does not contribute to absorption in the UV. 

\begin{figure}
  \centering
  \includegraphics[width=\columnwidth, height=\textheight, keepaspectratio]{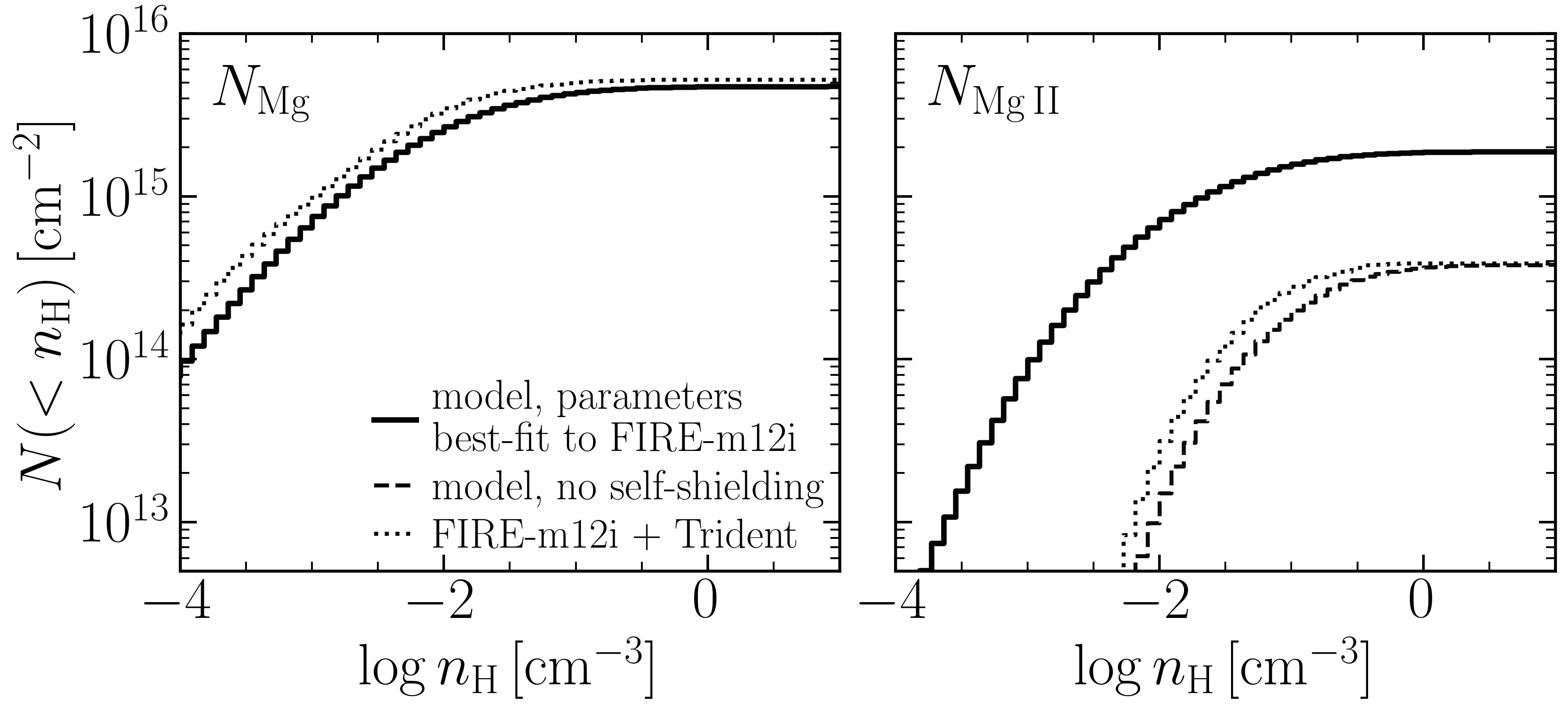}
  \caption{Difference in ion columns between FIRE and the model. Curves plot cumulative Mg (\textit{left}) and \ion{Mg}{ii} (\textit{right}) column densities at \(R_\perp=0.2R_{\rm vir}\) versus gas density, in mock sightlines through the model (solid line), through the model without accounting for self-shielding (dashed, right panel only), and in mock sightlines through FIRE snapshots (dotted). The difference in \ion{Mg}{ii} is primarily driven by the stronger shielding in the model relative to that in FIRE.} \label{fig:Plot_Number_13_Analytic_Model_vs_FIRE_Mg_and_MgII_Diagnostic}
\end{figure}

To identify the origin of the difference between the model and FIRE at small impact parameters, in Figure~\ref{fig:Plot_Number_13_Analytic_Model_vs_FIRE_Mg_and_MgII_Diagnostic} we compare Mg and \ion{Mg}{ii} column densities at $R_\perp=0.2\Rvir$ in the model with those in FIRE. We show cumulative column densities as a function of the maximum $\nH$ included in the column density calculation. The Mg column versus density relation in the model is similar to that in FIRE. The \ion{Mg}{ii} column is however higher by a factor of $\sim5$ in the model relative to FIRE. When shielding is removed from the model calculation the \ion{Mg}{ii} columns become comparable to those in FIRE (dashed line in right panel of Fig.~\ref{fig:Plot_Number_13_Analytic_Model_vs_FIRE_Mg_and_MgII_Diagnostic}). The difference in \ion{Mg}{ii} is thus driven by differences in how shielding is calculated. 
In the model shielding is significant at $r=0.2\Rvir$ due to neutral gas at larger radii, with $\NHIatt\simeq1.1\times10^{20}\cm^{-2}$ (eqn.~\ref{eq:NH_fid_l}). This shielding substantially increases the \ion{Mg}{ii} ion fraction at densities of $\sim10^{-3}\cm^{-3}$ relative to the non-shielded case (Fig.~\ref{fig:Plot_Number_3_Analytic_Model_f_ion_vs_nH}). In FIRE only gas with $\nH>0.01\cm^{-3}$ is shielded (\citealt{Hopkins18}), so gas with $\nH\sim10^{-3}\cm^{-3}$ has a negligible \ion{Mg}{ii} fraction.

Last, we note that model parameters listed in Table~\ref{table:FIRE} are similar among the different FIRE simulations, indicating small variance between different FIRE halos in these properties. Figure~\ref{fig:Appendix_Number_1_FIRE_5Sims_Parameters_Variations_vs_Redshift} in the Appendix shows that this similarity also holds at other redshifts. 
The parameters best-fit to FIRE are also similar to the parameters best-fit to DESI data (Table~\ref{table:mcmc_priors}), indicating that FIRE simulations have density and metallicity profiles similar to those suggested by the DESI data in the context of the turbulence-dominated model. 

\subsection{Comparison to \texorpdfstring{\protect\citet{Kakoly25}}{Kakoly et al. (2025)} and \texorpdfstring{\protect\citet{Lan25}}{Lan et al. (2026)}}\label{s:previous results}

Our results extend the physical picture developed in \citet{Kakoly25} into a quantitative model of the observed radial absorption profiles. That work argued that strong UV lines would be saturated with $b\sim v_{\rm vir}$ when the inner CGM is turbulence-dominated, and thus exhibit characteristic equivalent widths of $W_\lambda\sim 2\lambda v_{\rm vir}/c\sim1\,$\AA. This order-of-magnitude estimate is apparent in the DESI data and in the model at inner CGM radii (Fig.~\ref{fig:Plot_Number_8_DESI_vs_Model_BestFit_EW_vs_R_perp}), supporting its applicability. We note that the model calculation herein introduces two additional factors to the $W_\lambda$ calculation which are not included in the order of magnitude estimate. 
The factors $f_b<1$ reduce $b$ relative to the turbulent velocity scale, whereas the saturated curve of growth introduces a factor $\sqrt{\ln\tau_0}$. These two factors partially offset one another. For example, for \ion{Mg}{ii} we find $f_b=0.3$ and $\tau_0\approx100$ at $0.2\Rvir$ so $f_b\sqrt{\ln\tau_0}=0.6$.

\cite{Lan25} interpreted the relative strengths and kinematics of Mg II, Fe II, and C IV in the same DESI data used here. They identified three characteristic components (their Figs. $11-12$), namely dense gas producing Mg II and Fe II in the inner CGM, intermediate-density gas producing all three ions at \(0.2\lesssim r/R_{\rm vir}\lesssim0.5\), and diffuse C IV-bearing gas at larger radii. Our model provides a physical foundation for this density and radial ordering, by attributing the radial decline to that expected from momentum conservation (eqn.~\ref{eq:momentum_eq turb}), and by attributing the density spread at each radius to turbulent fluctuations (Fig.~\ref{fig:Plot_Number_2_Analytic_Model_nH_vs_r_Profile}).

\section{SUMMARY}
\label{s:summary}

Previous studies have shown that the inner CGM of \(\sim L^\star\) galaxies can be supported primarily by turbulence and coherent inflow/outflow, rather than by thermal pressure, when the cooling time of virial-temperature gas is shorter than the dynamical time \citep{Fielding17, Stern20, Stern21A, Stern21B, Lochhaas20, Gurvich23, Pandya23, Kakoly25}.
In this paper, we develop an idealized physical model for this regime. Gas in the model is assumed to be in photoionization equilibrium, with a 3D turbulent velocity dispersion equal to the halo virial velocity, a mean density declining as \(\bar{\rho}\propto r^{-2}\), and a lognormal density distribution at each radius driven by the supersonic turbulence (Fig.~\ref{fig:Plot_Number_2_Analytic_Model_nH_vs_r_Profile}). These model assumptions are shown to be realized in FIRE-2 simulations of Milky Way-mass galaxies at $z=1.5$ (Figs.~\ref{fig:Plot_Number_5_FIRE_5Sims_Parameters_Variations_vs_Radius} -- \ref{fig:Plot_Number_6_Analytic_Model_vs_FIRE_m12i_Mass_Weighted_PDFs_nH_vs_T_Plus_CLOUDY}).

We use the model to predict mean equivalent width profiles versus impact parameter of different ions, using FIRE simulations to calibrate the fraction of the turbulent velocity field sampled by each ion (Fig.~\ref{fig:Plot_Number_7_f_vel_vs_log_nH_Calibration_Using_FIRE_Trident}). Model predictions are compared with recent DESI measurements from \cite{Lan25} of star-forming $\sim L^\star$ galaxies at $z=1.5$ (Figs.~\ref{fig:Plot_Number_8_DESI_vs_Model_BestFit_EW_vs_R_perp} -- \ref{fig:Plot_Number_9_MCMC_Fit_Corner_Plot_Model_Parameters}), and with predictions based on mock spectra through the FIRE simulations (Figs.~\ref{fig:Plot_Number_12_FIRE_Trident_vs_Model_EW_vs_R_perp} -- \ref{fig:Plot_Number_13_Analytic_Model_vs_FIRE_Mg_and_MgII_Diagnostic}).

\vspace{0.2cm}
\noindent
Our main conclusions are as follows.
\begin{enumerate}
    \item The model reproduces the broad amplitudes and radial trends of 39 mean DESI measurements spanning ten transitions of \ion{Mg}{i}, \ion{Mg}{ii}, \ion{Fe}{ii}, \ion{Al}{ii}, \ion{Al}{iii}, and \ion{C}{iv} over \(0.1< R_\perp/R_{\rm vir}<0.5\) (Fig.~\ref{fig:Plot_Number_8_DESI_vs_Model_BestFit_EW_vs_R_perp}). Predicted values are typically within a factor of \(\approx2\) of the measurements across nearly two decades in equivalent width, with the largest residuals occurring for \ion{Mg}{i} and \ion{Fe}{ii}. The inferred parameters are (Table~\ref{table:mcmc_priors} and Fig.~\ref{fig:Plot_Number_9_MCMC_Fit_Corner_Plot_Model_Parameters}): a CGM mass in units of the halo baryon budget of $f_{\rm CGM}=0.5\pm{0.2}$, a CGM metallicity normalization of $Z(0.2R_{\rm vir})/{\rm Z}_\odot=0.5\pm0.2$ and power-law slope of $\alpha_Z=-1.4\pm0.4$, and a turbulence parameter $b_t=0.7\pm0.2$, 
   for the median \(M_{\rm halo}=10^{11.9}\,{\rm M_\odot}\) and \(z=1.5\) of the DESI sample.
    \item The quality of the fit across multiple ionization states, together with the values of the best-fit parameters, support the underlying assumptions of the model. The inferred \(\fcgm\approx0.5\) is consistent with independent measurements based on the kSZ effect \citep{Hadzhiyska26}. The inferred \(Z(0.2R_{\rm vir})\approx0.4\,{\rm Z_\odot}\) is comparable to the ISM metallicity of central galaxies at this mass and redshift, as expected if turbulence creates strong ISM--CGM mixing. The value of \(b_t\approx0.7\) agrees with the value inferred from turbulent density distributions in FIRE. Our results thus suggest that the $z=1.5$ progenitors of Milky Way-like galaxies have a cool turbulent inner CGM with a broad density distribution supported by supersonic turbulence.
    \item The relatively weak \ion{Al}{iii} transitions provide the strongest constraints on the total metal and gas columns because they remain less saturated than transitions of more abundant elements (Figs.~\ref{fig:Plot_Number_10_Model_True_Free_Parameter_Variations_W_vs_R_perp} -- \ref{fig:Plot_Number_11_Model_Dynamics_and_Nuisance_Variations_W_vs_R_perp}), and on their own imply a substantial cool baryon reservoir independent of detailed model assumptions (Fig.~\ref{fig:Plot_Number_10_Model_True_Free_Parameter_Variations_W_vs_R_perp} and eqn.~\ref{eq:AlIII}). 
    \item CGM simulated in FIRE support the physical assumptions of the model, with turbulent velocities comparable to the virial velocity (Fig.~\ref{fig:Plot_Number_5_FIRE_5Sims_Parameters_Variations_vs_Radius}), and most of the gas mass is cool ($\sim 10^4\K$) at \(0.1\lesssim r/R_{\rm vir}\lesssim0.5\) with broad lognormal density distributions at each radius (Fig.~\ref{fig:Plot_Number_6_Analytic_Model_vs_FIRE_m12i_Mass_Weighted_PDFs_nH_vs_T_Plus_CLOUDY}), consistent with results of previous studies \citep{Gurvich23, Kakoly25, Sun26}.
    Density and metal profiles in FIRE are similar to those deduced from fitting the model to DESI measurements (Table~\ref{table:FIRE}).
    \item Direct FIRE+\trident\ calculations predict somewhat lower equivalent widths than our idealized models, generally by factors \(\lesssim2\) and by up to \(\sim3\) for \ion{Fe}{ii} (Fig.~\ref{fig:Plot_Number_12_FIRE_Trident_vs_Model_EW_vs_R_perp}). This is mainly due to differences in how shielding from ionizing radiation is calculated between FIRE and the idealized model, which result in less shielding from the UVB at inner CGM radii in FIRE than in the model (Section~\ref{s:desi_comparison}). 
\end{enumerate}

Taken together, these results provide observational evidence that a thermal pressure-supported, volume-filling hot CGM phase with $T\sim\Tvir$ is not always dominant, but rather forms with increasing halo mass as predicted since the late 1970s \citep{rees77, silk77, White78, Birnboim03, keres05}. 
The CGM of the \(z\approx1.5\) progenitors of Milky Way-like galaxies appears to have not yet completed this transition, with gas at inner radii remaining cool and supported predominantly by turbulent pressure rather than by thermal pressure.
\section*{ACKNOWLEDGEMENTS}
\label{s:acknowledgements}

AK and JS were supported by a grant from the US-Israel Binational Science Foundation \#2024262.
TWL acknowledges support from the National Science and Technology Council (NSTC 113-2112-M-002-028-MY3) and the Yushan Fellow Program by the Ministry of Education (MOE-115-YSFMS-0003-001-P2; NTU 115V2020-1). CAFG was supported by NSF through grants AST-2108230, AST-2307327 and AST-2606015; by NASA through grants 80NSSC22k0809, 80NSSC22K1124 and 80NSSC24K1224; by STScI through grant JWST-AR-03252.001-A; and by BSF through grant \#2024262. 
Numerical calculations were run on the Northwestern computer cluster Quest, the Caltech computer cluster Wheeler, Frontera allocation FTA-Hopkins/AST20016 supported by the NSF and TACC, XSEDE/ACCESS allocations ACI-1548562, TGAST140023, and TG-AST140064 also supported by the NSF and TACC, and NASA HEC allocations SMD-16-7561, SMD-17-1204, and SMD-16-7592.
In the analysis, we utilized the \textsc{yt v4.4} toolkit (\citealt{Turk2011, yt_project}), the \textsc{Trident v1.3} code (\citealt{Hummels2017, trident_docs}), and the \textsc{Amiga Halo Finder} (\textsc{AHF}; \citealt{Knollmann2009}). All analysis scripts were developed in \textsc{Python 3.10}. Figure~\ref{fig:Plot_Number_1_Schematic_Comparison_Between_Two_Physical_Pictures_of_the_CGM} was generated using OpenAI's image-generation tools.
\section*{DATA AVAILABILITY}
\label{s:data_availability}

The DESI equivalent-width measurements used in this work are taken from \citet{Lan25}. A public version of the \textsc{GIZMO} code is available at
\url{http://www.tapir.caltech.edu/~phopkins/Site/GIZMO.html}. FIRE data products, including FIRE-2 simulation snapshots, initial conditions, and derived data products, are available at \url{http://fire.northwestern.edu/data/}. The derived data underlying the figures and the model calculations presented in this work are available from the corresponding author upon reasonable request.
\bibliographystyle{mnras}
\bibliography{References}
\appendix

\section{Redshift evolution of FIRE-estimated model quantities}
\label{app:fire_parameter_evolution}

\begin{figure*}
  \centering
  \includegraphics[width=\textwidth, height=\textheight,
  keepaspectratio]{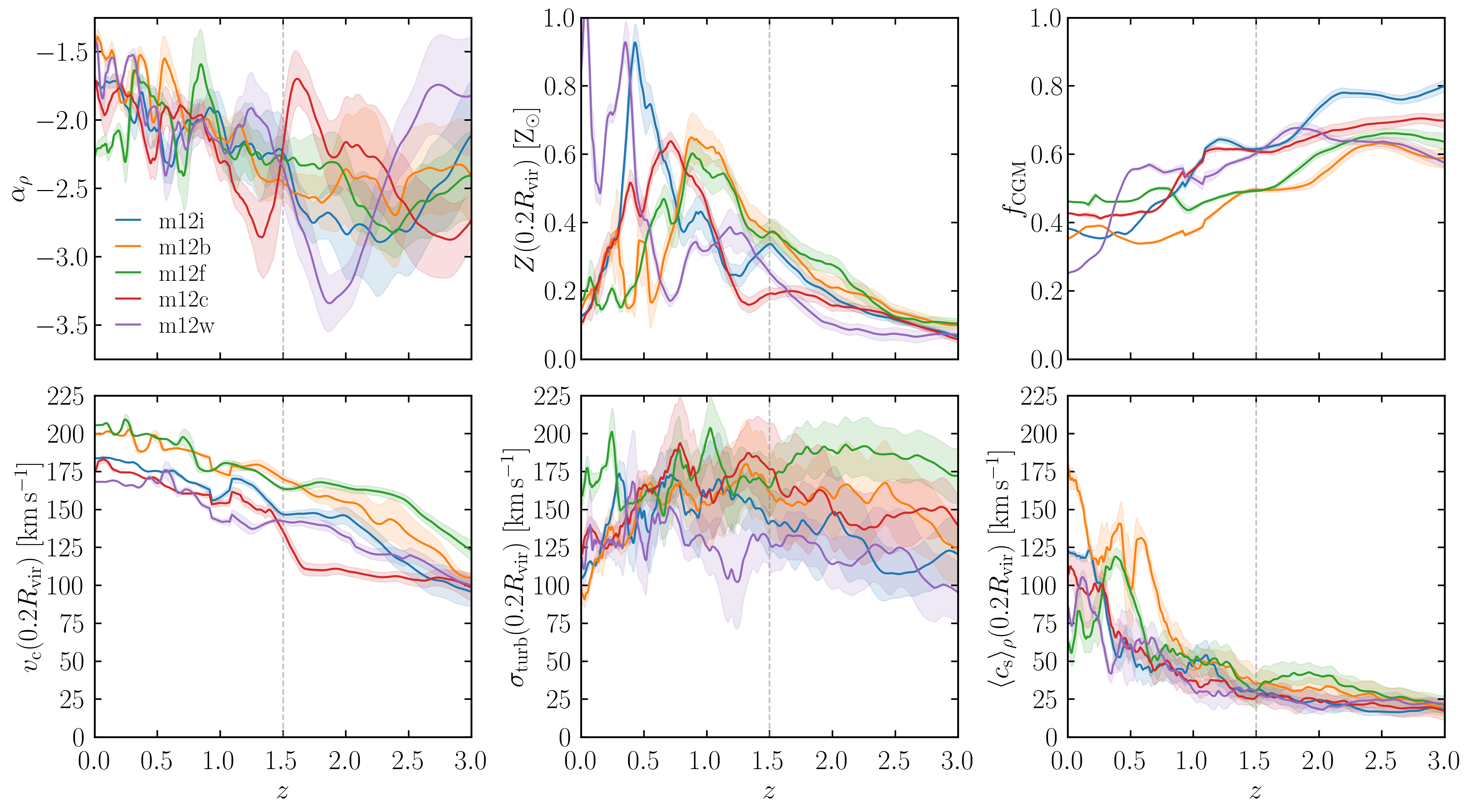}
  \caption{Redshift evolution of quantities entering the model, estimated from five FIRE Milky Way-mass halos. \emph{Top row:} slope of the mean density profile, metallicity at \(0.2R_{\rm vir}\), and CGM gas mass relative to the halo baryon
  budget. \emph{Bottom row:} circular velocity, turbulent velocity, and mass-weighted sound speed at \(0.2R_{\rm vir}\). Solid curves show moving averages, while shaded bands show the corresponding dispersion. The vertical dashed line marks the redshift focused on in this work. The five halos exhibit similar evolution. The increase in mass-weighted sound speed toward low redshift and the associated decrease in turbulent velocity are a result of the dominance of thermal support at low redshift.} \label{fig:Appendix_Number_1_FIRE_5Sims_Parameters_Variations_vs_Redshift}
\end{figure*}

We examine how the FIRE-estimated quantities entering the model evolve with cosmic time, beyond the \(z=1.5\) snapshots analyzed in the main text. Fig.~\ref{fig:Appendix_Number_1_FIRE_5Sims_Parameters_Variations_vs_Redshift} shows their redshift evolution in the five FIRE Milky Way-mass halos. The simulations exhibit similar qualitative trends. 
The top row shows the evolution of the density slope, metallicity normalization, and CGM gas fraction, while the bottom row shows circular velocity, turbulent velocity, and sound speed, all evaluated at \(0.2R_{\rm vir}\). The sound speed rises substantially toward low redshift, indicating inner CGM virialization as found by previous studies \citep{Stern21A, Gurvich23, Kakoly25}. 

\FloatBarrier
\bsp
\label{lastpage}
\end{document}